%% file: main.tex
\documentclass[longbibliography,nofootinbib,aps,prx,superscriptaddress,twocolumn]{revtex4-2}

\input{preamble}

\newcommand{\ictqtgdansk}{International Centre for Theory of Quantum Technologies, University of Gda\'nsk, 80-309 Gda\'nsk, Poland}
\newcommand{\itistlisbon}{Instituto de Telecomunica\c{c}\~oes, Av. Rovisco Pais 1, 1049-001 Lisboa, Portugal}
\newcommand{\istlisbon}{Instituto Superior T\'ecnico, Universidade de Lisboa, Av. Rovisco Pais 1, 1049-001 Lisboa, Portugal}
\newcommand{\inlbraga}{International Iberian Nanotechnology Laboratory (INL), Av. Mestre Jos\'e Veiga s/n, 4715-330 Braga, Portugal} 
\newcommand{\ufpr}{Departamento de F\'isica, Universidade Federal do Paran\'a, 81531-980 Curitiba, PR, Brazil}
\newcommand{\usp}{Department of Mathematical Physics, Institute of Physics, University of São Paulo, Rua do Matão 1371, São Paulo 05508-090, São Paulo, Brazil} 
\newcommand{\torontochemistry}{Department of Chemistry and Centre for Quantum Information and Quantum Control, University of Toronto, 80 Saint George St., Toronto, Ontario, M5S 3H6, Canada} 
\newcommand{\ensinria}{DIENS, \'Ecole Normale Sup\'erieure, PSL University, CNRS, INRIA, 45 rue d'Ulm, 75005 Paris, France}
\newcommand{\quicsnist}{Joint Center for Quantum Information and Computer Science (QuICS), NIST \& University of Maryland, College Park, MD 20742, USA}

\newcommand{\pisa}{Dipartimento di Fisica, Universit\`a di Pisa, Largo B. Pontecorvo 3, 56127 Pisa, Italy}

\newcommand{\cambridgephys}{Hitachi Cambridge Lab., J.J. Thomson Avenue, Cambridge CB3 0HE, United Kingdom}

\newcommand{\edinburgh}{School of Informatics, University of Edinburgh, 10 Crichton Street, Edinburgh EH8 9AB, United Kingdom}
\newcommand{\royalholloway}{Department of Computing, Security, and Mathematics, Royal Holloway, University of London, Egham, Surrey TW20 0EX, United Kingdom}
\newcommand{\waterlooiqc}{Institute for Quantum Computing and Department of Physics \& Astronomy, University of Waterloo, Waterloo, Ontario Canada N2L 3G1}

\newcommand{\icfo}{ICFO- Institut de Ciencies Fotoniques, The Barcelona Institute of Science and Technology, 08860 Castelldefels, Spain.}
\newcommand{\ulm}{Institute of Theoretical Physics, Ulm University, Albert-Einstein-Allee 11, 89081 Ulm, Germany} 
\newcommand{\iqst}{Center for Integrated Quantum Science and Technology (IQST), 89081 Ulm, Germany} 

\newcommand{\konstanzshort}{Department of Politics and Public Administration, University of Konstanz, Konstanz, Germany} 
\newcommand{\heidelberg}{Institute for Theoretical Physics, Heidelberg University, Philosophenweg 16, 69120 Heidelberg, Germany} 
\newcommand{\inesctec}{INESC TEC, Rua da Universidade, 4710-057 Braga, Portugal}
\newcommand{\perimeter}{Perimeter Institute for Theoretical Physics, 31 Caroline Street North, Waterloo, Ontario Canada N2L 2Y5} 
\newcommand{\waterloo}{Department of Physics and Astronomy, University of Waterloo, Waterloo, Ontario, Canada, N2L 3G1} 
\newcommand{\ionq}{IonQ Inc.}
\newcommand{\maryland}{Institute for Physical Science and Technology, University of Maryland, College Park, MD 20742, USA}
\newcommand{\brcp}{Basic Research Community for Physics e.V., Germany}
\newcommand{\edinburghsoftlab}{Quantum Software Lab, School of Informatics, University of Edinburgh}

\begin{document}

\title{Accelerating research through human-AI collaboration: \\ A case study in quantum foundations}

\setlength{\skip\footins}{12pt}
\def\thefootnote{$\star$}\footnotetext{These authors contributed equally.}\def\thefootnote{\arabic{footnote}}

\author{Rafael Wagner$^\star$}
\email{rafael.wagner@uni-ulm.de}
\affiliation{\ulm}
\affiliation{\iqst}

\author{Elisabetta Girardi$^\star$}
\affiliation{\konstanzshort}

\author{Rudi B. P. Pietsch$^\star$}
\affiliation{\ulm}
\affiliation{\iqst}

\author{John H. Selby$^\star$}
\affiliation{\ictqtgdansk}

\author{Jan Bulling$^\star$}
\affiliation{\ulm}
\affiliation{\iqst}

\author{Lorenzo Catani}
\affiliation{\inesctec}
\affiliation{\inlbraga}

\author{Carles Roch i Carceller}
\affiliation{\icfo}

\author{Tobias Haas}
\affiliation{\ulm}
\affiliation{\iqst}

\author{David Schmid}
\affiliation{\perimeter}

\author{Gabriela Wójtowicz}
\affiliation{\ulm}
\affiliation{\iqst}

\author{Y\`il\`e Y\={\i}ng}
\affiliation{\perimeter}
\affiliation{\waterloo}

\author{Roberto D. Baldij\~ao}
\affiliation{\perimeter}
 
\author{Vinicius Pretti Rossi}
\affiliation{\ictqtgdansk}
 
\author{Pedro R. Dieguez}
\affiliation{\ufpr}

\author{William F. Braasch, Jr.}
\affiliation{\quicsnist}

\author{Laurens Walleghem}
\affiliation{\heidelberg}

\author{Yujie Zhang}
\affiliation{\perimeter}
\affiliation{\waterlooiqc}

\author{Kishor Bharti}
\affiliation{\ionq}
\affiliation{\quicsnist}
 
\author{Costantino Budroni}
\affiliation{\pisa}

\author{Mina Doosti}
\affiliation{\edinburgh}
\affiliation{\edinburghsoftlab}

\author{Emmanuel Zambrini Cruzeiro}
\affiliation{\istlisbon}
\affiliation{\itistlisbon}
 
\author{Farid Shahandeh}
\affiliation{\royalholloway}

\author{David R. M. Arvidsson-Shukur}
\affiliation{\cambridgephys}

\author{B\'arbara Amaral}
\affiliation{\usp}
\affiliation{\torontochemistry}

\author{Susana F. Huelga}
\affiliation{\ulm}
\affiliation{\iqst}
 
\author{Ulysse Chabaud}
\affiliation{\ensinria}

\author{Ana Belén Sainz}
\affiliation{\ictqtgdansk}
\affiliation{\brcp}

\author{Nicole Yunger Halpern}
\affiliation{\quicsnist}
\affiliation{\maryland}

\author{Martin B. Plenio}
\affiliation{\ulm}
\affiliation{\iqst}

\begin{abstract}
Science is entering a new era, shaped by the interaction between researchers and artificial intelligence (AI) agents acting as assistants. This interaction opens new possibilities for scientific inquiry, as AI tools become increasingly capable of addressing complex research tasks. In mathematics and theoretical physics, this makes a particular resource more valuable than ever:  well-motivated, comprehensive lists of open problems. When tractable, these problems can be solved collectively, at unprecedented speed and relatively low cost, by human-AI collaborations. In this contribution, we argue that a community-driven, open, curated, structured database organizing such problems is, in itself, an increasingly valuable resource. Such a resource may curb the mass production of rapidly generated low-quality, unguided, and redundant research outputs, and may ease the challenges of assigning intellectual property, attribution, and value to research. We also develop a methodology that puts this perspective into practice. As a case study, we implement it on a proposed list of open problems for the subfield of quantum foundations concerned with generalized contextuality. The complete list can be found in the \opencontext~online database. Beyond the identification of open problems, we argue that realizing this opportunity at scale requires new community-level infrastructures, particularly mechanisms for coordinating efforts across groups, tracking partial progress, and assigning credit fairly. Our case study joins a growing number of initiatives through which the research community is exploring how to best integrate AI systems into research to accelerate progress without harming scientific practice.
\end{abstract}

\maketitle 
{\setlength{\parskip}{0.30em}\tableofcontents} 


\section{Introduction}\label{sec:intro}

\subsection{Motivation}\label{subsec:motivation}

Recent advances in artificial intelligence (AI) have accelerated scientific progress, notably in mathematics~\cite{davies2021advancing,fawzi2022discovering,Romera_Paredes2023mathematical,bubeck2025earlyscienceaccelerationexperiments} and physics~\cite{guevara2026singleminusgluontreeamplitudes,du2024largeequation,schwartz2026resummationcparametersudakovshoulder}. This acceleration is driven by an emerging research model shaped by the interaction between skilled human researchers and generative large language models (LLMs). Human-AI collaborations~\cite{georgiev2025mathematicalexplorationdiscoveryscale,collins2024building,naskrcki2025mathematical,zheng2026aicomathematicianacceleratingmathematicians,xu2021artificial,li2026perspectiveaiquantumopensource,reed2026principlestechniquesagenticresearch,shirobokov2026discoveringformallyverifiedquantum,liu2026autoresearchclawselfreinforcingautonomousresearch}, involving varying degrees of human guidance, have contributed to solving research-level mathematics problems~\cite{openai2026finitetimeblowup,openai2026navierstokesrepo,claude2026zetazeros,OAI:Local-smoothing-for-the-Euclidean-wave-equation-October-25-2026,openai2026math,alexeev2026primitivesetsvonmangoldt,2611.claimed-riemann-hypothesis-proof}, settling open questions in quantum information and computation~\cite{tomamichel2026strongconversestabilizercodes,bharti2026twocopynondistillabilitywernerstates,fraser2026twocopydistillabilitywernerstates,fu2026solution2copydistillabilitywerner,pauwels2026bipartiteboundinformationexists,kondra2026sharpquantumcapacitythresholds,adesso2026optimalitygaussianentanglementformation,turturean2026aaronsonambainis,blanc2026proofaaronsonambainisconjectureexposition,chaturvedi2026finitenpalevelcharacterizes,pakhunov2026finitelevelnpahierarchy,pakhunov2026phasetransitionexactnessnpa}, and formalizing central mathematical results~\cite{claude2026fermatslasttheorem,jiang2026solversresearchlargelanguage,cureton2026axiom-cfsg}, among other contributions~\cite{asai2026synthesizing,du2025deepresearchbenchcomprehensivebenchmark,faulhuber2026lineardependencetimefrequencyshifts,tao2026JacobianDigestion,openAI2026TenAdvances,OAI:The-Exponential-Time-Hypothesis-is-False-October-25-2026}. As a result of this rapidly evolving mode of investigation, research fields historically relying on specialized and  technically intensive problem-solving skills are now confronting a period of reassessment~\cite{krenn2022onscientific,ferguson2026thefuture,tao2026mathematicsageai,avila2026severemisalignment,tanswell2026enshittification}, as researchers ask how to adapt to such a new and powerful tool.

Alongside these advances, human-machine interactions have also exposed a number of specific challenges that the research community finds itself compelled to confront. These challenges were, in many cases, already present, but advances in AI have scaled them up dramatically. One such issue is the wasteful duplication of effort. Before LLMs, having independent researchers addressing the same problems was largely considered beneficial. Now, researchers who tackle the same problem can delegate its solution to the same commercially available LLMs, which tend to return similar outputs. In this context, duplication of effort adds costs without necessarily adding diversity. Another issue is the growing volume of literature, and how to handle it. As the marginal cost of generating a paper falls, submissions to preprint servers and peer-reviewed journals can grow faster than the community's capacity to evaluate them, burdening journals, editors, and referees~\cite{aps2023appropriateuseAI,iop2025aipeerreview,kusumegi2025scientific,garisto2026editorial}. This also raises a further concern, which is one of motivation: research questions and their solutions can be generated haphazardly, with little regard for whether they were worth asking in the first place. 

Some other challenges are new to human-machine collaborations. One example is the handling of intellectual property and attribution~\cite{stokelwalker2023chatgpt,formosa2024chatgpt}. When a researcher prompts an agent with a problem and lets it independently search the literature, synthesize knowledge, solve the problem and present the results, it becomes unclear to whom credit ought to be apportioned: to the person who posed the problem, to the authors of the work the agent drew upon, to whoever curated the underlying tools or data, to the AI model, or to some combination of these. Existing metrics for evaluating progress and promoting attribution were not designed with this division of labor in mind. Another example is unequal access to AI: As these tools become instrumental, researchers with greater access may work at the frontier of their field, while those without may be left behind. 

Against this  background, we intend to articulate a perspective on how human-AI collaborations could accelerate research, together with a methodology that puts it into practice.\footnote{Crucially, we put this methodology forward as one testable option within a plural landscape of approaches. Different communities, problems, and individual researchers will likely be best served by different modes of collaboration; see  Sec.~\ref{subsec:perspective}.} Our perspective builds on the distinction between two categories of research tasks: 

\begin{enumerate}
    \item \label{cat:closed} \textbf{Resolving well-specified problems.} These are problems for which the objects of study, assumptions, statement, and criterion for a correct solution are fixed in advance. At least in principle, existing techniques suffice to solve them. The task is to find a solution that the community will accept as correct. Such problems range from difficult to simple but useful ``low-hanging fruit'' problems.
    \item \label{cat:program} \textbf{Articulating a research program.} This work is required when the relevant objects, foundations, assumptions, and meaningful targets of a research direction are not yet fixed, and the task consists of deciding what they should be. In other words, the aim is not to solve a problem, but to work out what a good question, and a good answer to it, would even look like.
\end{enumerate}

Research is a substantially more nuanced process.  Nevertheless, this distinction helps characterize current AI capabilities: they are useful in type-\ref{cat:closed} tasks, sometimes contributing to them with little human intervention~\cite{feng2026aletheiatacklesfirstproofautonomously,an2026qedopensourcemultiagentgenerating,kim2026aiassisteddiscoveryconvexrelaxations}. In contrast, AI systems perform less reliably on type-\ref{cat:program} tasks~\cite{kirgis2026aiagentsconductopenended,weatherhead2025illusionsreflectionopenendedtask,shalyt2026aifolloweinsteinsfootsteps}, where they may fail in ways that are easy to miss. For example, an agent may subtly alter a technical concept's meaning, overlook a known result by engaging shallowly with the literature, or commit quickly to unpromising directions~\cite{kirgis2026aiagentsconductopenended}. In fact, for type-\ref{cat:closed} tasks that lack concreteness, agents may silently substitute an uninteresting variant of the intended question, or ``solve'' a weakened version of the problem while presenting it as the original. Because these failure modes are silent and subtle, one rarely catches them. Doing so demands that humans (possibly assisted by AI) scrutinize every step.

Given the pace of AI progress, it is conceivable that research will become fully automated~\cite{lu2026towards,arlt2025autonomousquantumphysicsresearch}. Frontier AI agents may eventually excel at type-\ref{cat:closed} and type-\ref{cat:program} tasks, rendering human intervention unnecessary or even unwanted, as it may slow the process (cf. the ``bitter lesson'' of AI research~\cite{sutton2019bitter} discussed in Sec.~\ref{sec:shortcomings}). Researchers have made many advances toward automated scientific discovery~\cite{boiko2023autonomous,lu2026towards,gottweis2025aicoscientist,schmidgall2025agentlaboratory,yamada2025aiscientistv2,novikov2025alphaevolve,mitchener2025kosmos,mansouri2026collaborativeaiagentsautonomous,ghareeb2026multiagent}. Yet, whether (and how) research will become fully automated remains unclear~\cite{krenn2026philosophy,krenn2022onscientific,lin2026recalibrating}. Even if full automation becomes technically possible, researchers will likely wish to keep directing their research agendas, so that full automation and human-AI collaboration become complementary modes of research. The difficulties outlined above will persist in the near term, and AI will grow harder to ignore in scientific work. Researchers are, therefore, compelled to pursue a plurality of concrete strategies for interacting with AI that address these difficulties.

\subsection{A suggestion from mathematics}\label{subsec:suggestion}

Current AI agents are widely held to suit type-\ref{cat:closed} tasks. Their suitability is particularly apparent in AI-assisted mathematics~\cite{tao2025machine,claude2026zetazeros,divoux2026matroidflatcountsunimodal,davies2021advancing,fawzi2022discovering,georgiev2025mathematicalexplorationdiscoveryscale,jiang2026solversresearchlargelanguage,naskrcki2025mathematical,alexeev2026primitivesetsvonmangoldt}, one of the most prominent scientific applications of frontier AI models. One notable collaborative effort in mathematics is worth dwelling on, because it illustrates how the above-mentioned difficulties can be mitigated:~the effort to catalog, formalize, and solve the open problems formulated by the mathematician Paul Erd\H{o}s~\cite{feng2026semiautonomousmathematicsdiscoverygemini,barreto2026irrationality,erdos1957some,erdos1980old} (see also Ref.~\cite[Sec. 4.3, pg. 12]{jiang2026solversresearchlargelanguage}).

Erdős left behind an immense body of conjectures, scattered across hundreds of  papers~\cite{hoffman1998manwholoved,chung1998erdosongraphs}. Carefully navigating this literature is a daunting task for humans: some of his manuscripts contain hundreds of pages~\cite{erdos1980old}, with bibliographies to match. Before AI became available, determining which conjectures remained open, which had been solved, and which were folklore restatements of one another was a substantial research undertaking. AI systems accelerated all these tasks. They eased the labor of searching the literature~\cite{bubeck2025earlyscienceaccelerationexperiments}, extracting candidate conjectures~\cite{bloom2026blogretrospective}, translating between the idioms of neighboring fields, building an online database of open problems~\cite{bloom2026blogretrospective}, and verifying proposed solutions in interactive theorem provers~\cite{xin2024deepseekproveradvancingtheoremproving} (such as \href{https://lean-lang.org/}{\texttt{Lean}}~\cite{moura2021lean4}). The resulting database~\cite{bloom2026blogretrospective} (available at \href{https://www.erdosproblems.com/}{\texttt{ErdosProblems.com}}) did not just record the problems; it gave the mathematics community a shared object to organize around~\cite{jiang2026solversresearchlargelanguage}. Perusing it, researchers can now see which problems remain open, discuss strategies, help search for new problems, and deploy AI agents to search the literature for partial progress and overlooked solutions. 

\begin{figure*}[t]
    \centering
    \includegraphics[width=0.85\textwidth]{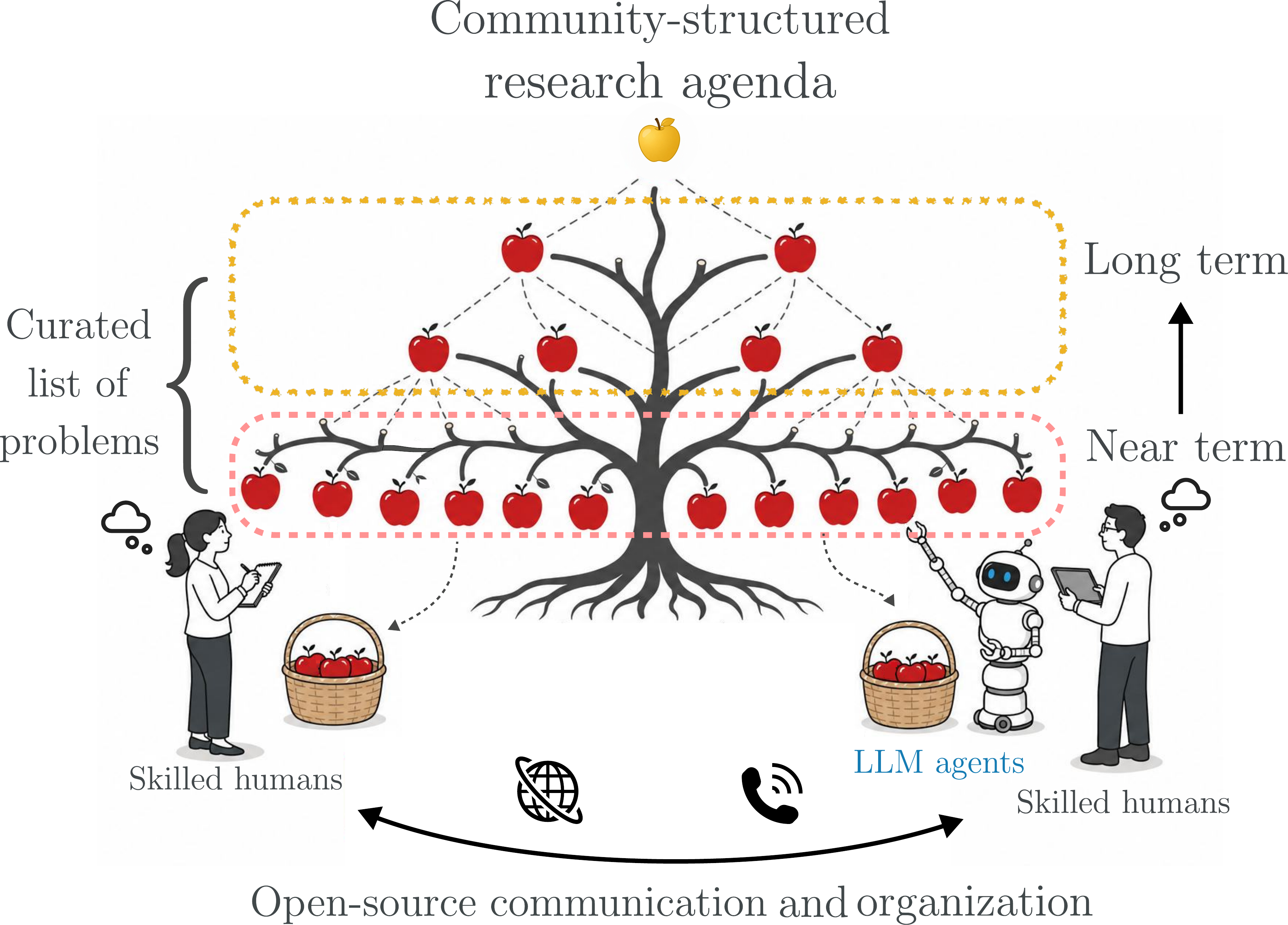}
    \caption{\textbf{A methodology for accelerating research through human-AI collaboration.} Near-term, precisely stated problems are drawn from, and remain anchored to, the long-term goals of a research program. Skilled humans, working independently or with LLMs, resolve these problems and organize their results. Open online communication and organization allow the community to exchange progress and partial results, and to revisit and restructure current problem assignments.}
    \label{fig:proposal}
\end{figure*}

The  \href{https://www.erdosproblems.com/}{\texttt{ErdosProblems}} database addresses some of the difficulties described in Sec.~\ref{subsec:motivation}. Independent attempts at the same problem, carried out in different silos and culminating in rediscovery, became visible and avoidable once everyone could access one catalog. The database also tempers the risk of mass-producing small, low-value outputs. Progress on a hard, listed problem need not be published to be recorded and valued. The community can inspect each contribution and the techniques used to reach it. This scrutiny then indicates which contributions merit publication in established venues, namely, those whose solutions prove useful, offer insight, or open new research avenues~\cite{alexeev2026primitivesetsvonmangoldt,alon2026remarksdisproofunitdistance}. 

As a result of this  communal  effort, new solutions to  Erd\H{o}s's open problems are  being reported as provided by human-AI collaborations~\cite{feng2026semiautonomousmathematicsdiscoverygemini,georgiev2025mathematicalexplorationdiscoveryscale,jiang2026solversresearchlargelanguage,openAI2026TenAdvances} or  by AI alone~\cite{bloom_erdos_openai_proofs,OAI:A-power-saving-for-planar-unit-distances-September-23-2026,OAI:Quasipolynomial-Bounds-for-Arithmetic-Progressions-September-23-2026,OAI:The-geometric-case-of-the-Erdos-similarity-conjecture-October-5-2026,OAI:Quantitative-Superexponential-Bounds-for-van-der-Waerden-Numbers-September-23-2026,OAI:Short-Egyptian-fractions-September-25-2026,OAI:Monochromatic-finite-sums-and-products-in-the-positive-integers-September-23-2026,OAI:A-classification-of-finite-Euclidean-Ramsey-configurations-September-23-2026,OAI:The-hypercube-Ramsey-number-has-linear-order-September-23-2026,OAI:The-hypercube-Ramsey-number-has-linear-order-September-23-2026,OAI:A-linear-cycle-and-edge-decomposition-of-every-graph-September-24-2026,OAI:The-joint-Dickman-law-for-consecutive-integers-September-24-2026,OAI:An-asymptotic-formula-for-the-number-of-totients-September-25-2026,OAI:The-Euclidean-plane-is-not-five-colorable-September-23-2026,OAI:Cycle-clique-Ramsey-numbers-September-25-2026,OAI:The-weak-pinned-planar-distance-theorem-September-23-2026,OAI:A-Logarithmic-Independence-Bound-for-Clique-Free-Graphs-September-25-2026,OAI:Weighted-Dilation-Graphs-Smooth-Shifted-Primes-and-Totient-Fibers-September-24-2026,OAI:Bounded-Step-Walks-on-Gaussian-Primes-September-26-2026}.  In some cases, the literature already contained solutions to the problems, or to close relatives of them~\cite{bubeck2025earlyscienceaccelerationexperiments}. In other cases, AI agents proposed solutions that restated earlier works while presenting them as original. In yet other cases, AI agents solved open problems using techniques that led to new insights~\cite{jiang2026solversresearchlargelanguage,openAI2026TenAdvances}. Moreover, accessing the \href{https://www.erdosproblems.com/}{\texttt{ErdosProblems}} database makes it possible not only to benchmark AI agents, but to gauge how fast and meaningful~\cite{vandoorn2026shortegyptian,bloomvandoorn2026unitfractions} human-AI collaborations are at tackling research-level mathematical problems~\cite{jiang2026solversresearchlargelanguage,feng2026semiautonomousmathematicsdiscoverygemini,woodruff2026acceleratingscientificresearchgemini}. 

The \href{https://www.erdosproblems.com/}{\texttt{ErdosProblems}} database is not the only initiative in mathematics to have grown recently with the help of automated tools and AI. It is, however, exemplary for our purposes because it is built around a list of open problems. Most researchers keep such lists privately, assembled according to their own judgment of what is interesting. These lists are valuable because they record a researcher's taste, guide their students, and seed collaborations. Public lists have additional advantages, and should be considered as a useful complementary approach to the solution of open problems. This is especially true in the present context: As AI makes solving well-posed problems cheap, posing them and verifying their solutions become the scarcer skills. A public database along the lines of the  \href{https://www.erdosproblems.com/}{\texttt{ErdosProblems}}  database could offer researchers the opportunity to explore ideas more rapidly through the conceptualization and dissemination of open questions and research directions. Seizing this opportunity, however, demands a shift in how one values this type of research output, and a careful investigation of how best to make that shift. 

\subsection{A perspective on human-AI collaboration}\label{subsec:perspective}

The motivations discussed in Sec.~\ref{subsec:motivation} and the lessons drawn in Sec.~\ref{subsec:suggestion} point to a format of academic output well suited to human-AI collaboration: curated collections of open problems anchored in a research agenda. In what follows, we restrict our attention to research ecosystems in which skilled humans are an integral part of the research process.\footnote{This excludes, for instance, emerging research ecosystems in which AI systems carry out research autonomously, or in which humans working with powerful AI systems, but without domain expertise, play the central role. Our perspective does not apply to these complementary modes of research, nor does it downplay their potential relevance.} We define skilled humans as those capable of understanding, refining, improving, studying, and critically assessing the input prompts to, and the  output of, AI assistants. Building on the successes of the initiative described in Sec.~\ref{subsec:suggestion} (and others like it, reviewed in Sec.~\ref{sec:methodology}), we aim for a progress- and community-oriented process of problem selection and solution, one designed to scale and to remain focused as it does so.  

We stress that the community-oriented collaborative process we envision is intended to \emph{coexist} with the work of researchers who pursue problems independently, not to replace or suppress it. Independent work suits some problems and researchers better than the communal process that our perspective puts forward would. Furthermore, alternative communal proposals may work better than ours. Our proposal, however, is concrete, timely, and could address some immediate AI-related challenges.

As illustrated in Fig.~\ref{fig:proposal}, we envisage researchers unifying under a common research program, articulating it through shared venues (conferences, workshops, seminars, private communication, and online discussions) and shaping its long-term goals. These goals describe existing lines of inquiry and serve primarily organizational purposes. We do not posit that they represent any absolute truth about what is worth pursuing; they are provisional, evolving, and alert to developments at the foundations of the subfield in question. The goals, in turn, motivate a larger, curated collection of near-term, precisely stated problems, each traceable to the goal (or goals) it serves.

Initiatives of the kind we propose may follow different organizational principles. They may differ, first, in how problems are shared. Problems can be made available to the public (e.g., through open online databases) or secretly shared within teams. They may differ, second, in how the collection evolves. In some initiatives, problem selection may be continuously revised and updated. Others may adopt a fixed set of problems for a given time period. In that case, community members may still suggest problems and goals for future consideration, which are recorded separately from the fixed initial list. Once the period has elapsed, or the current list has been fully resolved, the community can use this experience as a basis for discussing which problems (and strategies) advanced the goals. New problems can then be selected, with the process repeated cyclically.

For concreteness, we adopt the latter approach. We selected a fixed set of problems through shared venues\footnote{In our case, these were private correspondence and discussions at the \href{https://quidiqua4.sciencesconf.org/?lang=en}{\texttt{QuiDiQua 4}} conference.} and will track their progress for a fixed period of one year. The problems live in an open online database,~\opencontext, which serves as an arena for discussion, progress tracking, the exposition of ideas, and the analysis of partial results, among other kinds of contribution. A fixed list and a fixed period create a controlled setting for our case study, in which the initiative's successes and failures can be assessed, qualitatively and quantitatively, once the period ends. We commit to reporting both in a white paper. Section~\ref{sec:methodology} details these organizational choices and the main features of the~\opencontext~database.

We chose the problems within the subfield of quantum foundations that studies \emph{generalized contextuality}~\cite{spekkens2005contextuality}. Quantum foundations investigates the conceptual structure of quantum theory, from the principles that single it out to the question of which of its features are essentially nonclassical. Generalized contextuality, in turn, is a leading proposal for answering the latter. It provides a formal definition that can be argued to capture what it means for experimental data~\cite{mazurek2021experimentally}, physical theories~\cite{schmid2024structuretheorem,soltani2025noncontextualontologicalmodelsoperational,soltani2026decouplinglocal,schmid2021unscramblingomelettecausationinference}, or elements of such a theory~\cite{zhang2026reassessing,zhang2026quantifiers} to be nonclassical. Section~\ref{subsec:case-study} explains the reasoning behind our choice of subfield, while Sec.~\ref{sec:case-study} reviews the topic and describes a preliminary research agenda for it.

As we now argue, the proposed structure has the potential to alleviate the difficulties of duplication, volume, and motivation discussed in Sec.~\ref{subsec:motivation}. Redundant efforts become visible once a shared record of who is working on what is available, rather than remaining hidden until the results circulate. Once visible, overlapping efforts can be coordinated. Researchers may combine their approaches into a \emph{joint} effort, divide the remaining work, or pursue \emph{distinct} strategies. Which of these happens is, of course, a choice for the researchers involved, who may differ in their creative processes, interests, and reasons for working independently. Making ongoing work visible is therefore not meant to force collaboration. It is only meant to let researchers who share an interest in a problem find one another and decide how to proceed. How freely researchers make such choices will also depend on how their work is evaluated. If being first counts for more than doing the work well, the incentive to race may outweigh the incentive to coordinate. This long-term challenge and others that go beyond any single initiative, including ours, are discussed in Sec.~\ref{sec:discussion-outlook} (in particular in Sec.~\ref{sec:shortcomings}).

Our proposal also addresses the risk that AI may reduce the incentive for human collaboration. Now that individuals can work with several AI agents and independently pursue their own lines of research, isolation could grow. In some areas of experimental physics, the need for large and costly measurement setups makes collaboration unavoidable. Theoretical physics has no comparable material constraint, apart from access to large computational clusters.\footnote{Although computing does not constitute a fundamental constraint on the development of theoretical physics, it is an important exception worth considering. Some theoretical work already relies on supercomputers, and theorists may come to compete for the computational resources required by AI, just as experimental communities compete for instrument time (see Sec.~\ref{subsec:broader_challenges}).} Its counterbalances to isolation (conferences, workshops, schools, refereeing, and informal discussion) are social conventions, sustained by incentives that AI may weaken. For instance, presenting unpublished ideas may come to feel even riskier, because others could rapidly develop those ideas---with AI assistance or through autonomous AI systems---without giving fair credit to the researchers who proposed them. Researchers could then increasingly replace human collaborators with AI agents. Our proposal thus portrays AI as a tool for expanding human collaboration, not as an obstacle to it.

We envisage that an infrastructure built around a shared database could also ease the pressure to publish, and thereby improve the literature. Career advancement currently depends, to a large extent, on publication counts, citation counts, and $h$-indices. Researchers therefore have strong incentives to produce many papers, even when each is less substantial. AI systems amplify these incentives, since they make it cheap to turn every small advance into a paper and submit it directly to preprint servers (such as the \arxiv) or to journals. In our proposal, a partial advance can instead first be submitted to the database itself, where the community can inspect, judge, and refine it before consolidating it into a paper.\footnote{This dynamical process of treating AI, and human-AI, generated material mirrors Tao's ``proof digestion''~\cite{tao2026mathematicsageai,tao2026JacobianDigestion,tao2026sendovdigestion,tao2026partial} of solutions to mathematical problems, in which complex work is broken down, scrutinized, and refined by the community in a human-oriented manner, before reaching a polished form and entering the existing literature. } Because each submission is timestamped and attributed, the database itself records who contributed what to a problem, and when, so that credit no longer depends on rushing each step into print. This lighter-weight intermediate stage is more dynamical, and gives researchers a recognized alternative to publishing each step separately. As a secondary benefit, it also concentrates scarce reviewing attention where it is most needed. Once more, however, an important caveat applies. The pressure will ease only if hiring, promotion, and funding committees also come to value contributions that never become standalone papers.

In addition, a database that serves as a collaborative hub should address the concern, raised in Sec.~\ref{subsec:motivation}, that research questions can now be generated haphazardly. In our case, we do so by requiring that every problem in the database be explicitly traceable to at least one long-term goal of a shared research program. Progress on a problem is therefore judged by how far it advances that program, not by technical difficulty or novelty alone.

This infrastructure has also the potential to address, albeit only partially, the attribution concerns described in Sec.~\ref{subsec:motivation}. As noted above, researchers may feel uneasy about sharing research ideas in open databases, since someone else could use AI to solve a shared problem quickly and then claim ownership of both the question and the answer. This concern is particularly understandable in today's highly competitive academic environment, shaped by the structure of the funding system and by precarious work conditions. A shared database, however, records who first posed each problem, who advanced it, who verified or corrected a solution, and who made it human-readable. Such a record helps protect priority at the level of the ideas and contributions that lead to papers, not only at the level of the papers themselves.\footnote{Ideally, researchers who take up a problem that someone else has publicly formulated would acknowledge its source, as good academic practice already suggests, and the record makes doing so easy. Given how central the unease about sharing ideas is, we will assess at the end of the one-year trial whether the database reduced disputes over credit or, instead, increased them.}

Credit, moreover, need not require domain expertise. Credit can extend to those who contribute to solving a problem with AI tools despite lacking subject-matter depth. This form of contribution is similar to how large-scale formalization  relies on computer scientists with more software expertise than mathematical training~\cite{tao2025machine}. In practice, recognizing this form of contribution without undermining domain expertise means rewarding not only the final output of a research problem but also the posing of good questions; the polishing and revision of promising human or AI-generated material; the openness in acknowledging use of AI; the infrastructure needed to counter fast AI-generated ``slop''~\cite{loader2026slop}; solution curation, database moderation, and refereeing; foundational work~\cite{hardy2010physicsneedsquantumfoundations}; and the preparation of human-readable pedagogical expositions~\cite{sanderson2026mathmorethanproof}. Recognizing these contributions could accelerate AI-assisted research while raising its quality.

Concerning unequal-access challenges, a collaborative open database offers a concrete way to mitigate (even if certainly not eliminate) the silos created by unequal AI access. Skilled researchers without  access to frontier AI models\footnote{It remains unclear how far access to frontier AI systems will become a bottleneck in the long term. On the one hand, open-weight models, whose parameters can be freely downloaded, have trailed the closed frontier by only a few months on aggregate capability measures~\cite{epoch2025openweightsvsclosedweightsmodels,epoch2026openclosedecigap}. On the other hand, a clearer gap persists on the hardest tasks~\cite{abouzaid2026proofthirdbatch}, and running frontier-scale open models still requires substantial computational resources.} can advance research meaningfully. They can assess, verify, and consolidate partial contributions initially produced with AI assistance by others---including non-skilled researchers. Humans with and without AI access can collaborate on shared problems, rather than forming  disconnected communities (Fig.~\ref{fig:proposal}). 

Experiments already benefit from a similar community structure~\cite{mcCarthy2024bigscience}. Large collaborations are common in experimental cosmology~\cite{desicollaboration2016desiexperiment}, astrophysics~\cite{lsst2019bettersupport,mcelwain2023jwstote}, and particle physics~\cite{aad2024theatlas}. In these fields, researchers jointly produce and interpret data, and collectively articulate and maintain a shared research agenda. This agenda must be carefully thought out, since it requires motivating and building large experimental devices. Doing so involves outlining major and minor problems, specifying what feasible and meaningful outputs should look like, determining how to make progress, and reporting updates openly, so that the community can respond to results, scrutinize anomalies, and plan for the future.

These experimental communities need not serve as a template to be exactly replicated. They show, however, what a community can achieve when it shares explicit targets that serve a common agenda. These experiments are large and centralized because their instruments are costly to build and operate. Theoretical research requires no comparable instruments, so researchers in a theoretical subfield need not organize themselves into a single collaboration. They may work independently or in small groups, choosing whether and when to engage with the communal structure we propose. Nevertheless, AI tools present theorists with an opportunity to collaborate in the spirit of these experimental communities. 

To conclude, it is worth being explicit about what our perspective does not entail. We are not arguing that human-AI collaborations are necessarily the best way to advance research, or that \emph{any} form of ``acceleration'' is desirable. Nor is this document a vague call to arms, gesturing at problems the community happens to face. In what follows, we propose a methodology for testing how such tools can be used, as one of many near-term strategies for thinking about, and acting on, a tool that is evidently here to stay.

\subsection{Outline of this paper}

The remainder of this perspective is organized as follows. In Sec.~\ref{sec:methodology} we propose our methodology (Fig.~\ref{fig:proposal}), position it among existing initiatives, and state the four design principles behind it. Section~\ref{subsec:case-study} explains why we chose generalized contextuality as our case study.  Section~\ref{subsec:curation} clarifies guidelines for problem specification  (\firstbox). In Sec.~\ref{subsec:coordination}, we describe the database of open problems, \opencontext. More specifically, we detail its features (\secondbox), the workflow by which a problem's status changes, and the moderation guidelines for handling submissions. Section~\ref{subsec:ethics} discusses the ethical challenges of human-AI collaborations. Furthermore, it also lists best practices for contributors (\thirdbox). Finally, Sec.~\ref{subsec:timeline} states what success and failure look like for the case study, the indicators we will report, and the one-year reassessment to which we commit.

Section~\ref{sec:case-study} delves into our case study. We provide background on generalized contextuality in Sec.~\ref{subsec:background-contextuality}. In Sec.~\ref{subsec:contextuality-program}, we outline three main pillars serving as broad goals that can structure a common research agenda. Section~\ref{subsec:program-to-problems} describes four exemplary problems drawn from~\opencontext. We conclude in Sec.~\ref{sec:discussion-outlook} with challenges that lie beyond the scope of our proposal, shortcomings of it, and directions for future work.

\section{Proposed methodology}
\label{sec:methodology}

In this  section, we concretize the vision outlined in Sec.~\ref{subsec:perspective}. The framework we articulate distinguishes itself from existing proposals and resources~\cite{tao2026crowdsourced,bloom2026blogretrospective,gowers2009massively,nielsen2010introduction,conjecturebench2026curated,osqar2026open,demaine2001topp} by focusing on a structured, community-governed process for problem selection, formulation, tracking, and resolution. At the same time, it draws inspiration from these initiatives, which are pursuing complementary directions.  Some of them aim primarily to collect and organize known open problems or related quantitative targets, such as the \href{https://www.erdosproblems.com/}{\texttt{ErdosProblems.com}} database~\cite{bloom2026blogretrospective}, the Open Problems Project (\href{https://topp.openproblem.net/}{\texttt{TOPP}})~\cite{demaine2001topp}, the  \href{https://github.com/bespokelabsai/conjecture-bench}{\texttt{ConjectureBench}}~\cite{conjecturebench2026curated} database, the Open Science Questions And Resources (\href{https://huggingface.co/datasets/Psynthetic/OSQAR}{\texttt{OSQAR}}) database~\cite{osqar2026open}, the Quantum Information and Quantum Computation Open Problem (\href{https://qiqc-op.com/}{\texttt{QIQCOP}}) Zoo~\cite{qiqcopzoo2026}, and Tao's crowd-sourced repository for optimization constants~\cite{tao2026crowdsourced}. Other initiatives emphasize different aspects of the research process, such as the \href{https://polymathprojects.org/}{\texttt{Polymath Projects}}, which demonstrate how a community can organize around a mathematical target and progress toward its resolution~\cite{gowers2009massively,nielsen2010introduction,cranshaw2011polymath}. 

AI-oriented efforts also resort to carefully formulated research problems in order to benchmark frontier generative LLM agents' capabilities. As an example, \href{https://critpt.com/}{\texttt{CritPt}}~\cite{zhu2026probingcriticalpointcritpt} benchmarks AI reasoning in frontier physics  via expert-authored research-level challenges  constructed with  machine-verifiable answers aimed at measuring capabilities and limitations of AI systems. Similar efforts in mathematics include \href{https://1stproof.org/}{\texttt{First Proof}}~\cite{abouzaid2026firstproof,abouzaid2026proofsecondbatch,abouzaid2026proofthirdbatch}, which uses already-solved research problems with a community-driven curation and evaluation process, and  \href{https://epoch.ai/frontiermath/open-problems}{\texttt{FrontierMath}}~\cite{frontiermath2026openproblems}, which  evaluates AI models using unresolved mathematical problems. These efforts range from large catalogs to selective collections. They all illustrate the value of making important open questions precise, visible, and easy for communities to engage with. 

In this context, our perspective combines the catalog side of such initiatives with the formulation of new problems and the crediting of those who pose them. As discussed in Sec.~\ref{sec:intro}, the practice of publishing open problems is not new: Within quantum information, an early example is the open-problem collection created by Krueger and Werner~\cite{krueger2005open,iqoqi2023openquantumproblems}.\footnote{A more recent example is Ref.~\cite{horodecki2022five}, which proposes five problems.} Our proposal, however, stands out by its distinct combination of the features it brings together. These include credit for problem posers, e.g., through citation or authorship; well-posed problems that advance a research agenda; a curated collection that records partial progress and revisions; and a  community effort that directs  human and AI-assisted work. Each of these features has precedents in the initiatives discussed above, but, to the best of our knowledge, \opencontext~is among the first quantum-foundations proposals to combine them within one framework.

Our methodology rests on four principles that guide the choices outlined in the subsections below. First, problem selection should be community-driven rather than imposed by any individual or small group, so that the resulting catalog reflects a collective judgment of significance (Sec.~\ref{subsec:curation} suggests strategies for implementing this principle). Second, the infrastructure should be live and publicly accessible, tracking status changes as they occur and not freezing at publication, remaining useful as the field evolves. Third, every problem should be traceable to one direction within a list of long-term, flexible, and cyclically scrutinized goals. Progress is therefore evaluated by program relevance and not by difficulty or novelty. Fourth, attributions should be fine-grained: they distinguish the posing, curating, solving, verifying, refereeing, and translating of problems into human-readable form. All contributions should be recognized and credited.

\subsection{Case-study selection}
\label{subsec:case-study}

Section~\ref{sec:intro} points toward the  subfields suited to our perspective: those driven by long-term research agendas for which proposing type-\ref{cat:closed} tasks is feasible; where type-\ref{cat:closed} problems are hard enough that a skilled human still finds them effortful; and where type-\ref{cat:program} work  remains beyond the scope of current AI systems. 

Some subfields of \emph{quantum foundations}~\cite{hardy2010physicsneedsquantumfoundations,landsman2017foundations} match these criteria, and the field as a whole has further features that make it a good test case. To start, the field is relatively small, which makes the effects of a new scientific practice easier to track. Its research is fundamental and lacks immediate commercial or military use. Mistakes, or unexpectedly rapid advances, therefore carry primarily intellectual---rather than economic, political or humanitarian---stakes. This makes the field a safe setting for an experimental case study in how research is organized. Moreover, since its literature uses several formalisms whose notation is hard for outsiders to parse, a curated list of well-posed problems lowers entry barriers for humans and AI agents alike. 

Furthermore, researchers in quantum foundations do not expect current or near-term LLMs to autonomously steer research toward promising new directions. This is despite AI having contributed to the field since well before their advent~\cite{bharti2020machinelearning,krenn2022onscientific}. Many quantum-foundations subfields are organized around distinct (sometimes minority or speculative) perspectives, grounded in serious mathematical and philosophical  scrutiny. Indeed, quantum-foundations research is often less aimed at deriving new technical results than with re-examining motivations, underlying assumptions, and the framing of research directions. Additionally, many of these subfields have matured to the point where their technical tools let researchers break their agendas down into near-term problems---the kinds of problems that current agents can tackle~\cite{liang2026divideandconquer,yu2025chainofreasoning}.

Within the field of quantum foundations, we propose that the subfield concerned with \emph{generalized contextuality}~\cite{spekkens2005contextuality} is a particularly well-suited candidate for our case study, for reasons of both substance and scale. On substance, one can construe the field as being organized around long-term goals; we substantiate this statement by presenting and motivating some of those in Sec.~\ref{subsec:contextuality-program}. The field also has  mature technical tools, which facilitate the framing of  open questions as concrete mathematical problems. On scale, the generalized-contextuality community is small and well-defined, both in the number of active researchers and in the mathematical formalisms used.  A small community facilitates a test of our methodology by enabling a direct collective observation and analysis of the methodology's successes, failures, and ongoing updates.\footnote{As a matter of fact, focusing on \emph{generalized} contextuality reflects our intent to target a smaller community, since contextuality as a whole is too broad a topic~\cite{budroni2022kochen,dzhafarov2016contextuality,auffeves2015contexts,abramsky2011sheaf,amaral2018ongraph} for a first case study.}

\subsection{Problem formulation and curation}
\label{subsec:curation}

After having specified a suitable subfield for the case study, we turn to the curation process, in which human judgment plays a central role. For a problem to be admitted to the active list, it should  meet the requirements shown in \firstbox. These requirements make problems sufficiently well-posed for AI agents to understand them ({\color{color_scheme}Clarity}~criterion) and to search the literature for earlier attempts and established results ({\color{color_scheme}Relevance} criterion). The selected problems should also be ones  whose resolution would advance the research program ({\color{color_scheme}Significance} criterion) without being obviously out of reach ({\color{color_scheme}Feasibility} criterion).\footnote{We deliberately leave ``near-term'' unquantified, and thus subject to the judgment of the poser and moderator. 
{\color{color_scheme}Feasibility} is judged relative to the date on which a problem
enters the list, which the database records, and what is within
reach will shift as AI capabilities evolve.}

\begin{criteriobox}{\hypertarget{box_1}{BOX I: Curation criteria}}
\vspace{0.12cm}
{\parbox[t]{\dimexpr\linewidth\relax}{
\textbf{(Clarity)}~The problem should be stated precisely, with fixed objectives and assumptions. In that way, what counts as a solution is unambiguous and one can prompt the problem into an AI agent.\newline  \\
\textbf{(Relevance)}~The problem must be well-motivated by the literature and traceable to at least one of the program's long-term goals. \newline  \\
\textbf{(Significance)}~The problem's resolution must meaningfully advance the  program's long-term goal(s). \newline  \\
\textbf{(Feasibility)}~The problem should be solvable with existing techniques and near-term AI assistance. This does not require easy problems, but ones not so far beyond current methods that even formulating a strategy is out of reach.
}}\par
\end{criteriobox}

In general, an initial working list of open problems can be assembled in several ways. For instance, organizing teams can solicit suggestions from researchers via private communication or use conferences and workshops to gather proposals. Once a database exists, additions are made through a community-selection process described in the database's guidelines. In our case, our initial list of problems was established via private communication, as well as discussions during a workshop. We have reviewed the problems so that they meet the criteria of~\firstbox. 

As already mentioned, for the present case study we fix the initial list of problems in advance. We are aware that this choice leaves out researchers who did not take part in assembling the list and who may wish to contribute problems of their own. To address this, \opencontext~offers a dedicated space in which anyone can propose further problems, which we record as \emph{additional problems}. Acceptance is subject to the same curation criteria from~\firstbox. Additional problems are displayed openly in the database, each with its own permanent link, and have the same features as the problems of the main list: researchers can work on them, submit contributions to them, and receive credit under the same rules. We nevertheless keep them separate from the main list, so that the one-year assessment can report results both for the main list alone and for all problems together. 

In our case study, we have deliberately kept the initial list modest in size---targeting somewhere between fifty and a hundred questions---instead of an exhaustive catalog of open problems. As assembled, the list contains 46 problems. Such a list is easier to populate, engage with, moderate, observe, revise, and learn from. 

\begin{figure*}[t]
\begin{criterioboxwide}{\hypertarget{box_2}{BOX II: Core database features}}
\vspace{0.2cm}
\begin{minipage}[t]{0.45\linewidth}
\begin{enumerate}[label=(\alph*), resume, leftmargin=0.15cm, itemindent=0pt, labelsep=0pt]
\item[]\begin{center}\textbf{--- Live problem status ---}\end{center}\smallskip Every problem statement has a status that is updated as work proceeds, as illustrated in Fig.~\ref{fig:workflow}. A problem may be marked:  ``{\color{black}\texttt{open}}'', ``{\color{black}\texttt{under revision}}'', or ``{\color{black}\texttt{solved}}''. \smallskip

\item[]\begin{center}\textbf{--- Partial advances ---}\end{center}\smallskip Researchers can submit attempted solutions, partial or negative results, reformulations, computational evidence, and questions about a problem's statement or scope, to the corresponding entry. No contribution is lost between listing and resolution. \smallskip

\item[]\begin{center}\textbf{--- Provisional material ---}\end{center}\smallskip Submissions need not be complete or rigorous to be recorded. They are only subject to the following lightweight moderation checks of Sec.~\ref{subsec:coordination}: relevance to the entry, the fixed format, and a named human contributor. A promising but incomplete argument or proof, or a partially verified computation enters the database as provisional and is flagged for revision.

\end{enumerate}
\end{minipage}%
\hspace{\dimen0}%
\begin{minipage}[t]{0.47\linewidth}
\begin{enumerate}[label=(\alph*), resume, leftmargin=0.2cm, itemindent=0pt, labelsep=0pt]
\item[] \begin{center}\textbf{--- Revision and digestion ---}\end{center}\smallskip Once submitted, material becomes available for other researchers (and AI agents) to inspect, revise, extend, or challenge. When the moderators receive a claimed solution, the problem enters the ``{\color{black}\texttt{under revision}}'' status:  researchers can submit revisions, written or recorded expositions, and comments to the claimed solution. \smallskip

\item[]\begin{center}\textbf{--- Contribution tracking} ---\end{center}\smallskip An entry accumulates contributions. The researchers involved in the problem statement, attempted solutions, and revisions collectively decide whether the result merits a  manuscript. We use this information for preparing progress reports. \smallskip

\item[] \begin{center}\textbf{--- Result updates ---}\end{center}\smallskip Once a manuscript regarding a listed problem is published, e.g., \ as an \arxiv~preprint, its entry should stay open to further updates, corrections, missing attributions, simplified proofs, generalizations, and follow-ups. 
\end{enumerate}
\end{minipage}
\vspace{0.2cm}
\end{criterioboxwide}
\end{figure*}

\subsection{Coordination}\label{subsec:coordination}

Recall from Sec.~\ref{subsec:motivation} that AI-assisted research calls for suitable coordination strategies to accelerate progress and avoid duplication.\footnote{We stress that duplication is not always undesirable: independent approaches can yield different insights, uncover hidden assumptions, and provide valuable verification, thereby strengthening a result. We aim to reduce \emph{unproductive} duplication of the kind mentioned in Sec.~\ref{subsec:motivation}.} Our strategy centers on one  open database of problems: \opencontext. It supports several uses. For example, researchers can submit blog-like posts to discuss a problem informally. Other uses are described in \secondbox. The functionalities of \opencontext~are designed to make the database a flexible collaborative coordination platform. Anyone can read the database. To contribute, one registers under one's own name, using an institutional account or a valid \href{https://orcid.org/}{\texttt{ORCiD}}, and sends a submission (a problem, a comment, a partial result, a blog post, a pointer to published work relevant to a problem, etc.) in a fixed format described shortly. The rules below govern how moderators handle submissions and how a problem's status changes.

\begin{figure*}[t]
    \centering
    \includegraphics[width=1\textwidth]{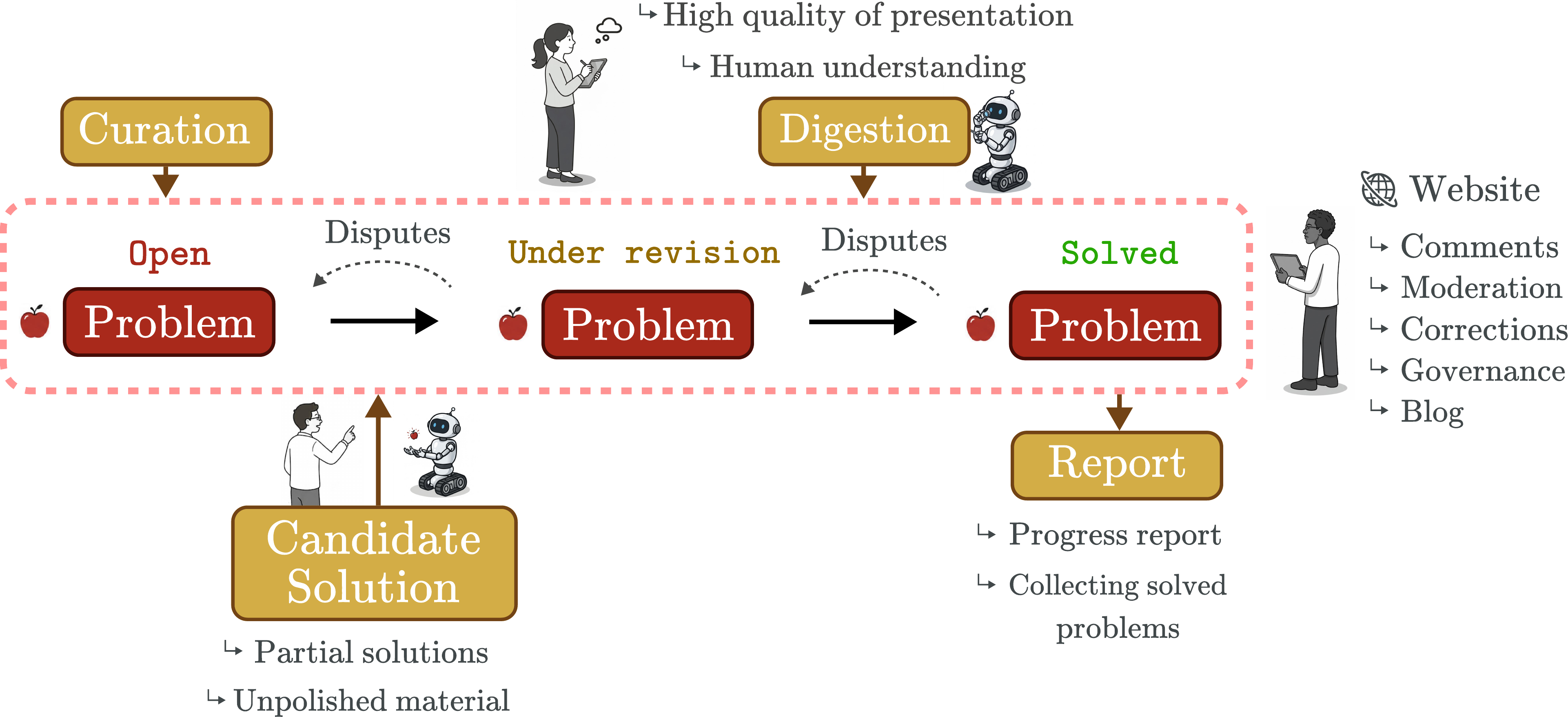}
    \caption{\textbf{Workflow and status updates.} Curated problems (\protect\firstbox) enter \opencontext~(dashed frame) with the label ``\texttt{open}'' attached to them. Submissions to a problem's entry include candidate solutions as well as revisions of the problem statement. A claimed solution, whether submitted to the entry or reported to the moderators in the form of a preprint, moves the problem to ``\texttt{under revision}''. The problem then enters a digestion~\cite{tao2026mathematicsageai} phase of \protect\secondbox: the community comments on and verifies the claim, possibly with AI assistance. If AI produced the claim, the community explains it in a form well-suited to human understanding. Moderators mark a problem as ``\texttt{solved}'' on the basis of a peer-reviewed publication or of independent endorsement of the solution's correctness and human readability. Disputes and corrections can return the problem to an earlier status. We will document and share the advances recorded in the database in a progress report.} 
    \label{fig:workflow}
\end{figure*}

Figure~\ref{fig:workflow} illustrates basic features of the workflow, from problem curation to resolution. We leave a more detailed description of governance practices to the~\opencontext~website. Once admitted, a problem enters the database as ``\texttt{open}''. Sec.~\ref{subsec:status-updates} specifies how its status changes. Contributions to a problem---an attempted solution, a partial result, a reformulation, or a comment---are attached to its entry. They can be submitted by their authors or brought to the moderators' attention through private communication, e.g., if a relevant preprint appears. 

Each contribution records a \emph{title}, the \emph{type} of material (be it an explanation of a problem's solution, partial results, independent verification, etc.), the extent to which \emph{AI tools} were used, and the \emph{name} of at least one human contributor who takes responsibility for the material. As detailed in Sec.~\ref{subsec:ethics}, we suggest that only high-quality presentations of claimed solutions, grounded in human understanding, be submitted to established venues (such as the \arxiv~or peer-reviewed journals). 

In the context of our proposal---different ones may choose distinct coordination strategies---a moderation team\footnote{The current list of moderators formed by some of the authors is displayed on~\opencontext.} handles submissions and edits to our database. Every submission reaches the moderators by e-mail or, optimally, through the submission channel on~\opencontext. After a lightweight check, the submission is posted under the relevant database entry, with a timestamp and its contributors' names. Routing every addition through moderators, instead of opening the database to direct editing, adds a light layer of human judgment. A moderator can check that a submission is relevant to its entry, does not duplicate existing material, and follows the best practices of~\thirdbox. These checks also help keep automated or anonymous mass submissions out of the database. This coordination strategy  resembles that used by preprint repositories~\cite{arxiv2026moderation,hexagon2026about}, namely little moderation, applied to filter out content that is unrelated, predatory, or otherwise unethical. The moderators do not adjudicate the correctness of claimed solutions or the quality of presentation at this stage. Later, they can adjudicate on a submission's correctness as independent researchers to change the status of a  problem, following a governance strategy for tracking progress and updating question status that we now discuss. 

\subsection{Status updates}
\label{subsec:status-updates}
Each problem in \opencontext~carries one of three statuses---``\texttt{open}'', ``\texttt{under revision}'', or ``\texttt{solved}''---which moderators update as work on it proceeds (Fig.~\ref{fig:workflow}). This subsection specifies when a problem moves between them. Briefly, a claimed solution moves an open problem to ``\texttt{under revision}'', where the community scrutinizes it. The problem becomes ``\texttt{solved}'' once the solution has been published, or once it is backed by humans who claim to understand it and to have it verified independently. As long as a claimed solution is actively disputed, however, the problem remains ``\texttt{under revision}''. A solved problem returns to ``\texttt{under revision}'' only on a substantiated challenge, and a problem under revision returns to ``\texttt{open}'' if the claim is withdrawn or the problem statement proves flawed. We close this subsection by discussing how this coordination process may fail and the remedies we intend to try.

\subsubsection{From \textup{``\texttt{open}''} to \textup{``\texttt{under revision}''}}

Upon receiving a claim on a problem's  solution, moderators change the status of the corresponding problem to ``\texttt{under revision}'' (see also~\secondbox). Researchers can then revise and comment on the claimed solution. At this stage, communal scrutiny establishes whether the problem has been solved. Such scrutiny may take different forms, ranging from explaining and improving the candidate solution's readability to verifying steps, checking approximations, and reproducing results. The solution must resolve the problem as stated, according to the  {\color{color_scheme}Clarity} requirement of~\firstbox. A proof of a weaker or otherwise modified problem is a partial advance, not a solution, and is recorded as such. The original problem then remains ``\texttt{open}'' and the modified statement is proposed as a new database entry. New submissions can also be made to problems ``\texttt{under revision}'', including additional solution claims. They should prioritize human understanding by commenting on existing results, offering further verification and replication, or through write-ups that are written clearly, or through recorded presentations. 

\subsubsection{From \textup{``\texttt{under revision}''} to \textup{``\texttt{solved}''}}

A problem's status is updated to ``\texttt{solved}'', with the discussion remaining present in its entry, in two cases: first,  if a solution has been published  and the moderators confirm that the publication settles the problem; second, if a solution has not been published, but the following criteria hold. (i) A human claims full understanding of the solution, with the  account appearing in a preprint repository  providing a digital object identifier, or directly in the database. Claimed solutions that are entirely AI-generated, or whose contributors do not claim to understand them fully, do not solve a problem, keeping it ``\texttt{under revision}''. (ii)~At least three humans who are independent of the solution's contributors and declare no conflict of interest---moderators, for example---have verified the solution. They may do so by commenting on the  proposed solution, by communicating privately with a moderator, or by sharing further material, such as a manuscript. Machine-checked formalization strengthens human verification but does not replace it.  (iii) Nobody is disputing the problem's solution; if active disputes exist, they must be resolved by community members or marked as solved by a moderator when evidence of the dispute's resolution is conclusive.

\subsubsection{From \textup{``\texttt{solved}''} to \textup{``\texttt{under revision}''}}

A solved problem returns to ``\texttt{under revision}'' only on a substantiated challenge. A challenge is a human-backed written submission  to the database entry identifying a gap or error in a problem's solution, reporting  a failed replication, or pointing  to a published result contradicting the claim. Any registered researcher may submit a challenge. The moderators reopen the problem once a researcher independent of both the challenger and the solution's contributors seconds it. 

\subsubsection{From \textup{``\texttt{under revision}''} to \textup{``\texttt{open}''}}

A problem under revision returns to ``\texttt{open}'' in two cases. First, if its contributors withdraw the claimed solution. The material stays attached to the entry as a provisional or negative result. Second, if the revision shows that the problem statement   was  flawed by being ambiguous, ill-posed, or dependent on an unstated, unproven assumption. The moderators return the  database entry's status to ``\texttt{open}''. They revise the problem statement, maintain the previous version and the submissions, and credit the researcher who identified the flaw (Sec.~\ref{subsec:curation}). 

\subsubsection{Potential limitations}

We regard the above as provisional rules. The moderators, in consultation with the community, can revise individual rules whenever the use of the database raises unanticipated difficulties. 

This coordination system may fail in a number of ways. We flag those that seem most likely, together with remedies we intend to try. One is the ``parking of problems''. A claimed solution  changes a problem's status to ``\texttt{under revision}'', which could signal to the community that it better spends its effort elsewhere.  However, as a solution's digestion~\cite{tao2026mathematicsageai,tao2026sendovdigestion,tao2026JacobianDigestion,tao2026partial} requires human attention, a flawed or unverified claim could keep a problem out of circulation. This possibility could tempt actors wishing to reserve a problem to submit such a claim deliberately. Acknowledging this  possibility, we propose to remedy it through credit assignment. We give credit for solving a problem within the online database to skilled researchers understanding and verifying its claimed solution. To make the incentive visible, an entry ``\texttt{under revision}'' displays the date of the claim and its number of independent verifications and expositions. We expect that valuing understanding by giving credit in this  way motivates researchers to pursue solution verifications.

Another potential challenge is the rapid submission of simultaneous AI-generated solution claims to a problem. Because humans can quickly produce AI-assisted attempts, they are likely to submit independent solutions to the same problem within days (or even hours) of one another. Again, the remedy might lie in the assignment of credit. The credit for solving a problem goes primarily to those who understand its solution and work on the problem's research direction. Therefore, being the first to submit an AI-generated claimed solution has only moderate relevance regarding credit. This rule  conveys  our proposal's rationale: an AI-generated purported solution can solve a research problem without necessarily accelerating the human understanding of a research direction, and it does not entitle the human prompting the AI to the sole credit for its solution.

\subsection{Ethical challenges and best practices}\label{subsec:ethics}

AI technology is transforming research work. Before its advent, workers performing complex, non-routine cognitive tasks were expected to be complemented, not displaced, by digital technologies. This expectation rested on the assumption that computers can perform only routine, codifiable tasks~\cite{autor2003skill,autor2022labor}. Artificial intelligence, particularly generative LLMs, challenges this assumption~\cite{berg2023automation}.

Research on the  impact of AI on knowledge work remains in its infancy. Largely, these  technologies are expected to complement and augment instead of completely replacing   human labor~\cite{chhibber2025will}. Structurally, we expect this to apply to research work. The replacement of human labor is prone to activities where the amount of work to be done is finite. Scientific research differs:  answered questions raise further  questions, so the stock of worthwhile work is unbounded. Productivity gains need not translate into fewer researchers, but can accelerate progress. 

This expectation aligns with  our  proposal, which promotes human-AI collaboration. While such collaborations promise to enhance efficiency, they  carry risks---from the weakening of our  critical thinking to leading us astray due to faulty information~\citep{kulkarni2024future}---and raise ethical concerns about academic integrity~\cite{renkema2024future} (see also Sec.~\ref{sec:shortcomings}). In addition, fruitful human-AI collaborations require economic, infrastructural, and human-capital resources that are distributed  unevenly~\cite{schipper2026automation}. These challenges exceed what   one academic initiative can remedy. We therefore limit ourselves to the scope of our project, and identify best practices for researchers  interested in addressing them. We outline some of them in \thirdbox. 

Some best practices  address the risk that human-AI collaborations may suffer from the \emph{collective-action problem}~\cite{friedberg2012conflict}. Such a dilemma arises when the costs of producing a collective good---in our case, partial results for and discussions  about a research problem---are concentrated, while the benefits are diffuse. Community members may then free-ride, neither engaging in the effort nor sharing partial progress, thereby preventing the collective good from being produced. Acknowledgments of  contributions can mitigate this dilemma by providing concentrated benefits. These include citations to those who share their work, even when someone else reaches and publishes the final solution.

\begin{criteriobox}{\hypertarget{box_3}{BOX III: Best practices}}
\vspace{0.12cm}
{\parbox[t]{\dimexpr\linewidth\relax}{
\textbf{(Prompt cautiously)}~Do not feed other researchers' unpublished material to  AI without their consent.\newline  \\
\textbf{(Be honest)}~Claim full understanding of your contribution only if you can follow all the arguments, explain why each step is needed, name its assumptions, and answer questions about its content. Declare partial understanding otherwise. \newline  \\
\textbf{(Avoid single-prompt outputs)}~Even when one prompt yields a promising solution to a problem, polish the material before submitting it to \opencontext. Where
possible, state which independent checks it has
passed, such as a run on a different AI system or
a machine-checked formalization. \newline  \\
\textbf{(Be polite)}~Agents have no feelings, humans do! The digestion~\cite{tao2026mathematicsageai} phase is public. Direct polite criticism at submissions, not at the involved researchers. \newline \\
\textbf{(Avoid duplication)}~Check whether anyone has claimed to solve the problem you are working on.  If  a claim exists, do not prepare a revised version to reflect ``your own style'' and submit it, but rather contribute
to its verification or refutation. Distinct solutions should offer distinct insights. \newline \\ 
\textbf{(Recognize effort)}~When preparing an exposition of  someone else's manuscript, or any work that benefited from \opencontext, acknowledge and  cite the contributions you (or your AI tools) drew on. The
sources of an AI output cannot be fully traced, so
treat this as due diligence: keep your session logs,
search the prior literature on the key techniques,
and state what you could not trace.
}}\par
\end{criteriobox}

A related concern is that a public record of who is working on what may  intensify competition and thus hinder human collaboration. Whether competition actually intensifies is an empirical question. We can gather only indirect evidence on it, such as near-simultaneous claims to one problem and disputes over credit, which we will report in the one-year assessment described in Sec.~\ref{subsec:timeline}. At  this  stage, our proposal addresses this concern by including an incentive for collaboration in our proposal. We will document progress  in a report. We will invite contributors to collaborate on, and share authorship of, the report (Fig.~\ref{fig:workflow}). In terms of the collective-action problem discussed above, such reports convert contributions  into a concentrated benefit.\footnote{The organization of the report (or reports) is left open, since the appropriate format depends on quantities we cannot anticipate. These include the number of contributors and form of advance in the open problems.}

Apportioning credit implies making  the use of AI tools transparent. Researchers' reporting of AI use, required of every submission (Sec.~\ref{subsec:coordination}), matters not only for credit-recognition reasons, but also because it allows us to benchmark the relevance of these tools to advance the field.

\subsection{Objectives, timeline, and expectations}\label{subsec:timeline}

Having described our methodology and infrastructure, we conclude this section by stating how we define success and failure in our case study, and over what time frame we intend to assess it.

We separate three claims that this work makes. First, current AI is 
useful for  type-\ref{cat:closed} tasks. Reviewed evidence in Sec.~\ref{sec:intro} supports this  claim. Second, research communities can benefit from coordinating through shared problems and explicit, evolving research programs. We regard this claim as defensible independently of AI.\footnote{We stress once more, however, that it is not a universal prescription (see Sec.~\ref{subsec:perspective}). Such coordination will not suit every researcher, every community, or every problem, and we support the pursuit of problems outside any shared agenda.} Third, an infrastructure for this coordination will improve credit attribution, broaden participation, and accelerate progress. This third claim is a \emph{hypothesis}, which our case study will test. 

One year after this perspective's public debut, two goals determine its success. The first goal is community engagement with the database, that is, researchers proposing additional problems, submitting partial progress, pointing to relevant preprints and publications, and revising one another’s contributions. To keep this goal checkable, we fix its thresholds in advance. We will count it as met if, within the year, at least $N=100$ researchers from at least $M=30$ institutions have contributed to the database, and at least $K=100\%$ of the problems in the main list have received at least one contribution other than a comment. We can estimate $N$ relative to the scale of two well-documented open collaborations in mathematics. In the first \href{https://polymathprojects.org/}{\texttt{Polymath Project}}, 27 people contributed within 37 days~\cite{gowers2009massively}, and in the  \href{https://teorth.github.io/equational_theories/}{\texttt{Equational Theories Project}}~\cite{bolan2025equational}, over 50 contributed. Because a small core often produces most of the activity in such collaborations~\cite{gargiulo2022distribution}, we will also report how contributions are distributed among contributors.

The second goal is the field's advancement, measured by the number of open problems partially or fully solved. We also record how much advance on each submission was produced by AI agents, by humans, and by their collaboration. We will also note cases in which AI output led to a human solution or simplification, and AI-generated claims
that no human has digested. The aim is to understand whether research structured in this form accelerates problem solving.

As empirical indicators of success, we will evaluate field advancement---in terms of both volume and quality---by the fraction of partial results consolidated in preprints. We will gauge attribution by whether manuscripts cite the database and  its contributors. Acceleration is the hardest to measure empirically, since no controlled comparison is available; however, the database  records status timestamps for each problem. These timestamps provide a problem's time-to-resolution, counted from the day the problem enters the list. They also give
the time between a claimed solution and its acceptance
as ``\texttt{solved}'', which we will report together with the number of independent verifications per claim. They describe the pace of work on the list and help provide some measure of acceleration. 

Beyond the  database's design choices, the success of such an endeavor depends on substantial process structuring,  management, and community behavior. No single paper can specify this in advance. Nonetheless, we identify conditions that constitute desiderata of differing  importance rather than mandatory preconditions.  Our database  is useful only to the extent that researchers use it.  The  platform is most valuable when researchers share partial work before it is polished for publication. To incentivize this, we credit shared partial results, record their provenance, and report them in the assessment described below.  While  we would  like  journals to value database contributions, for the present case study other researchers valuing contributions will suffice, as it will sustain engagement over one year. The community should also supply enough moderation and verification to keep the platform from becoming a source of noise. For a community as small as ours, the moderation described in Sec.~\ref{subsec:coordination} should suffice. The one-year assessment will report which of these  conditions were met.

At the end of the one-year period, we will assess the case study, including its database and its coordination mechanisms. The assessment will take the form of a white paper summarizing the progress made (if any), which methods proved effective, which require revision, and which problems remain open. Five design elements are open to revision in light of the data: the curation criteria of~\firstbox, the status-update rules, the moderation procedure, the size of the list, and the credit conventions. For each, the white paper will state what the data showed and what we change as a result. The white paper will also address scaling, namely whether to admit further subfields, either within \opencontext~or in coordination with existing or new initiatives. We commit to reporting negative outcomes with the same care as positive ones, including the possibility that the empirical claim above is simply not borne out by this case study. 

\section{Case study: Generalized contextuality}
\label{sec:case-study}

This section grounds the methodology of Sec.~\ref{sec:methodology} in a concrete setting: the subfield of quantum foundations concerned with generalized contextuality. We begin, in Sec.~\ref{subsec:background-contextuality}, by providing background information on this topic. We then articulate a research program, inferred from the  literature, that  organizes the \opencontext~database. We identify three pillars that serve as  overarching goals to which near-term problems are anchored (Sec.~\ref{subsec:contextuality-program}). Finally, we present four curated problems drawn from the database, to illustrate how such problems are structured, motivated, and potentially amenable to human-AI collaboration (Sec.~\ref{subsec:program-to-problems}).

\subsection{Background}
\label{subsec:background-contextuality}

Consider a  laboratory procedure in which experimentalists follow instructions for the \emph{preparation} $P \in \mathcal{P}$ of a physical system in some state, its \emph{transformation} $T \in \mathcal{T}$, and the extraction of data via a \emph{measurement} $M$ with outcome $k$. The pair $k|M \in \mathcal{E}$ is often called an \emph{effect}, and $\mathcal{P}$, $\mathcal{T}$, and $\mathcal{E}$ denote the sets of preparations, transformations, and effects that can in principle be implemented.\footnote{For simplicity, we focus on the prepare-transform-measure scenario. The framework described in this section, however, extends to more general scenarios~\cite{schmid2024structuretheorem,soltani2026decouplinglocal,schmid2024addressing}. In Sec.~\ref{subsec:program-to-problems}, we also consider \emph{fragments}~\cite{schmid2025shadowssubsystemsof}, in which we specify a restricted set of procedures that are available in a given experimental setup.} Suppose the instructions that specify such procedures are devoid of any interpretation, meaning that we are not concerned with the mechanistic details or with any model-specific description of what the system is doing, but only with the laboratory instructions that specify what is to be done. Suppose, moreover, that there is a well-defined statistical rule, $p(k|M,T,P)$, yielding predictions for the possible outcomes' likelihoods. A specification of these procedures, together with rules for composing them (e.g., a transformation may follow a preparation only if it acts on the type of system that preparation produces) and a statistical rule $p$ consistent with these compositions, is known in quantum foundations as an \emph{operational-probabilistic theory}~\cite{schmid2024structuretheorem,soltani2025noncontextualontologicalmodelsoperational,chiribella2010probabilistic,chiribella2011informational,dariano2017quantum,kunjwal2019beyondcabello}. 

Operational-probabilistic theories are meant to capture an instrumentalist approach to scientific inquiry. They are formalized within a mathematically rigorous framework for reasoning about any physical theory  that assigns consistent probabilities to experimental outcomes. In particular, this framework allows us to compare quantum theory with hypothetical alternatives~\cite{chiribella2016quantum,ying2025quantumtheoryneedscomplex,centeno2025symmetry}, and to attempt deriving it from suitable physical principles~\cite{muller2021probabilistic,chiribella2011informational,hardy2001quantumtheoryreasonableaxioms,chiribella2010probabilistic,masanes2011derivation,fritz2013local,amaral2014exclusivity}.

However, physicists usually do not think in instrumentalist terms when constructing a model or theory of a physical system to explain data such as $p(k|M,T,P)$. Instead, one typically accounts for the data by postulating an underlying physical mechanism in terms of ``elements of reality''~\cite{einstein1935can}. For example, one might explain a detector's click in terms of vibrations in the electromagnetic field, or explain the displacement of a piston in terms of the motion of particles in a heated gas.

Descriptions of this kind are captured by the \emph{ontological-models framework}~\cite{harrigan2010einstein}. We refer to the recorded lectures in Refs.~\cite{pirsa_PIRSA:26010058,pirsa_PIRSA:17070035,pirsa_PIRSA:17010038,pirsa_PIRSA:18020063,pirsa_PIRSA:16060104} for  pedagogical expositions. Given an operational-probabilistic theory (an \emph{operational theory}, for short), one begins constructing an ontological model for it by introducing parameters $\lambda \in \Lambda$. These \emph{ontic states} encode the ``physical state of affairs''~\cite{spekkens2007evidence} (the ontology) underlying each system's state. The model then translates each operational procedure into a description of its action on the ontic space $\Lambda$. It represents a preparation $P$ with a classical probability distribution $\mu_P$ over $\Lambda$. If $P$ determines the ontic state, $\mu_P$ assigns a unit probability to one specific $\lambda$. If classical uncertainty is present, $\mu_P$ assigns nonzero probabilities to multiple ontic states. These distributions $\mu_P$ are called \emph{epistemic states}~\cite{spekkens2007evidence}, since they reflect a lack of knowledge about the system's ontic state rather than, necessarily, any fundamental indeterminacy. 

The remaining procedures describe what happens to the system after preparation, with transformations updating its epistemic state and measurements producing outcomes conditioned on its ontic state. More formally, the model represents a transformation $T$ with a stochastic map $\Gamma_T$ between epistemic states, $\mu_P \mapsto \mu_P'$~\cite{schmid2024structuretheorem}. Accordingly, measurement effects reveal (in general only stochastically) a property of $\lambda$, and the model represents each effect $k|M$ with a response function $\xi_{k|M}$ over $\Lambda$. Some authors call the functions $\xi_{\circ  \vert M}$ \emph{Markov kernels}~\cite{hermens2019operationalist}. The quantity $\xi_{k|M}(\lambda)$ denotes the probability that a measurement $M$ yields outcome $k$ on a system in the ontic state $\lambda$. 

An ontological model adequately explains observed data only if it reproduces the operational theory's predictions $p(k|M,T,P)$ for every $k|M$, $T$, and $P$:
\begin{equation}\label{eq:total_probability_rule}
    p(k\vert M, T, P) = \int_\Lambda\int_{\Lambda} \xi_{k \vert M}(\lambda')\, \Gamma_T(\lambda' \vert \lambda) \,\mu_P(\lambda) \,\mathrm{d}\lambda'\, \mathrm{d}\lambda.
\end{equation}
A model satisfying this condition is called empirically adequate~\cite{schmid2024structuretheorem}. 

In summary, an ontological model posits a space of ontic states---the system's possible underlying ``states of affairs''~\cite{spekkens2007evidence}---and represents each operation by an object of classical probability theory. Combining these objects via Eq.~\eqref{eq:total_probability_rule}, it reproduces every prediction of the operational theory. The data  is thus accounted for not merely through the reproduction of outcome statistics, but through an underlying description of what the system is and how it responds to different procedures. In this sense, an ontological model embodies a realist stance toward the description of physical systems~\cite{pirsa_PIRSA:26010055}.

Physicists also call an ontological model of an operational-probabilistic theory a \emph{hidden-variable model}~\cite{kochen1990problem,bell1966onthe}. The term draws on early attempts to complete quantum theory with variables that, while ``hidden'' from direct observation, determine its predictions~\cite{bacciagaluppi2009quantum,bohm1966proposed,bohm1952suggestedone,bohm1952suggestedtwo,valentini2024brogliebohm}. Hidden-variable models underlie Bell's notion of local causality~\cite{bell1966onthe,wright2023invertible}, whose conflict with quantum theory is witnessed by the violation of Bell inequalities~\cite{brunner2014bell}.

Generalized noncontextuality can constrain ontological models~\cite{spekkens2005contextuality}. A noncontextual ontological model explains as economically as possible why two procedures can yield identically distributed data. To formalize this idea, we call two preparations operationally equivalent if they lead to the same probability for every in-principle achievable measurement outcome~\cite{spekkens2005contextuality,schmid2024structuretheorem}:
\begin{equation}
    P \simeq P' \ \Leftrightarrow\  p(k\vert M,T,P) = p(k|M,T,P'), \; \forall\, k\vert M, \, T.
\end{equation}
Likewise, two measurement-outcome pairs are operationally equivalent if every preparation that can in principle be implemented leads to the same probability for both:
\begin{equation}
    k|M \simeq k'|M' \ \Leftrightarrow\  p(k\vert M,T,P) = p(k'|M',T,P), \; \forall\, P, T.
\end{equation}
An analogous definition applies\footnote{Subtleties arise if the operational theory is not tomographically local~\cite{hardy2001quantumtheoryreasonableaxioms}: the definition must then cover $T$ acting on one component of an arbitrary bipartite state, not only on monopartite preparations~\cite{schmid2024structuretheorem}.} to transformations~\cite{spekkens2005contextuality,schmid2024noncontextualityinequalitiespreparetransformmeasurescenarios}. For two operationally equivalent procedures, the predictions coincide even though the laboratory instructions differ; any remaining distinction between the two procedures is a matter of labeling. Such labels are called contexts. Generalized noncontextuality constrains an ontological model to represent operationally equivalent procedures identically. Specifically,
\begin{equation}
    P \simeq P' \quad \implies \quad \mu_P = \mu_{P'},
\end{equation}
and the response functions of operationally equivalent measurement-outcome pairs obey an analogous condition, as do the stochastic maps of operationally equivalent transformations.

In summary, operational-probabilistic theories specify only laboratory procedures and outcome probabilities. The ontological-models framework provides explanations of these probabilities in terms of ontic states and classical probability theory. Finally, generalized noncontextuality constrains ontological models to represent operationally equivalent procedures identically.

Generalized noncontextuality is not as \emph{ad hoc} as it may seem. It generalizes Kochen and Specker's notion of noncontextuality~\cite{specker1960dielogic,kochen1990problem,budroni2022kochen}, hence the adjective ``generalized''. Philosophically, it rests on a methodological principle~\cite{spekkens2019ontologicalidentityempiricalindiscernibles}, inspired by Leibniz's principle of the identity of indiscernibles~\cite{forrest2017sepidentityindiscernible,rodriguez2025sepidentityindiscernible}.\footnote{Roughly, if one cannot distinguish two ``things'' by any possible observation, one has no reason to treat them as physically different. In the present discussion, if one cannot distinguish $P$ from $P'$ experimentally, an explanatory model should represent them identically.}

Two strategies for investigating generalized noncontextuality have emerged~\cite{schmid2024addressing}. The first, outlined above, predates the second and remains more widely used. Following this strategy, one seeks a noncontextual ontological model that reproduces an operational theory's predictions, typically using the operational equivalences among the procedures in an experimental scenario. Standard results of this approach include noncontextuality inequalities~\cite{kunjwal2015from,pusey2018robust,schmid2018all,schmid2024noncontextualityinequalitiespreparetransformmeasurescenarios,hazra2026efficient}  and linear programs~\cite{schmid2018all,selby2024linear}. With such programs, one tests whether a noncontextual model can explain a given set of experimental data. In spirit and methodology, this approach parallels the standard approach to Bell nonlocality~\cite{brunner2014bell}.

Recently, a second, more geometric, perspective has emerged. It recasts generalized noncontextuality in terms of convex geometry, rather than the algebraic (or measure-theoretic) formalism described above. This geometric approach uses the framework of \emph{generalized probabilistic theories}~\cite{plavala2023general,muller2021probabilistic,lami2018nonclassicalcorrelationsquantummechanics} by representing an operational theory geometrically. Operationally equivalent procedures share one representative: a vector (representing a class of equivalent preparations), or a linear functional (representing a class of equivalent measurement effects), or a linear map (representing a class of equivalent transformations)~\cite{soltani2025noncontextualontologicalmodelsoperational,schmid2024structuretheorem}.

Generalized probabilistic theories describe classical systems with simplicial state spaces,\footnote{A simplex generalizes a triangle and a tetrahedron to arbitrary dimensions. It is a convex set whose points can be written uniquely as probabilistic mixtures of ``extreme'' points (its vertices). This uniqueness is a fundamental feature of classicality in such theories. One can interpret each point of a classical state space as a probability distribution over a set of states.} classical effects, and classical transformations. In geometric terms, an operational theory admits of a noncontextual ontological model if and only if the corresponding generalized probabilistic theory embeds linearly into a classical one~\cite{schmid2021characterization,shahandeh2021contextuality,selby2023accessible,schmid2025shadowssubsystemsof}. The embedding must preserve the outcome probabilities. If the theory includes transformations and composite systems, the embedding must also preserve their composition.

\subsection{Research agenda}\label{subsec:contextuality-program}

The research agenda surrounding generalized contextuality starts from a no-go theorem: no generalized noncontextual ontological model can describe quantum theory~\cite{spekkens2005contextuality}.\footnote{Similarly, the state and effect spaces of quantum theory, when viewed as a generalized probabilistic theory, cannot jointly embed within a simplex~\cite{schmid2021characterization,shahandeh2021contextuality,selby2023accessible}.} This no-go theorem suggests the research directions that this subsection outlines.

One direction suggested by the no-go theorem concerns classicality. On an intuitive level, generalized noncontextual ontological models provide a classical description of an experiment. This observation begs a question: what role does noncontextuality play in our understanding of classicality, and how central is it to the notion as typically invoked across different research communities? If one can precisely specify the connection between noncontextuality and various notions of classicality, one may  further ask to develop this connection comprehensively.  This might be applicable to the entirety of quantum theory (and beyond), accounting for what it means for something to be classical, and how this sharpens our understanding of why nanoscale and quantum devices resist a classical explanation. 

Another direction concerns investigations on which assumptions to revise in response to this generalized-noncontextuality no-go result. For example, some researchers may abandon the assumptions behind the theorem and propose new ones, while remaining close to the existing framework's overall structure~\cite{gitton2024system}. Other researchers may instead preserve the principle behind noncontextuality---Leibniz's methodological principle~\cite{spekkens2019ontologicalidentityempiricalindiscernibles}, or the principle of operational no-fine-tuning~\cite{catani2023mathematical}---while reformulating the ontological-models framework~\cite{schmid2021unscramblingomelettecausationinference,catani2026bellgo}. 

A third direction involves more practical questions. Theoretically, the no-go theorem predicts experiments whose statistics no generalized noncontextual model can reproduce. An important feature of generalized noncontextuality is that one can derive noise-robust inequalities~\cite{mazurek2016experimental,mazurek2021experimentally,giordani2023experimental,rossi2026theoryagnosticnonclassicalitycertificationintegrated} that are also amenable to avoiding loopholes in experimental tests~\cite{schmid2025shadowssubsystemsof,pusey2019contextuality}. Yet how can we deal with the many technical details that arise in actual experiments? Quantum theory also predicts computational and information-processing advantages, but a device that achieves one need not owe it to contextuality. When a quantum protocol offers an advantage for a particular task, what role, if any, does contextuality play in that advantage? Answers to these questions make contextuality a resource that experimentalists can certify and that theorists can tie to the advantages of quantum devices.

\begin{figure*}[t]
    \centering
    \includegraphics[width=1\textwidth]{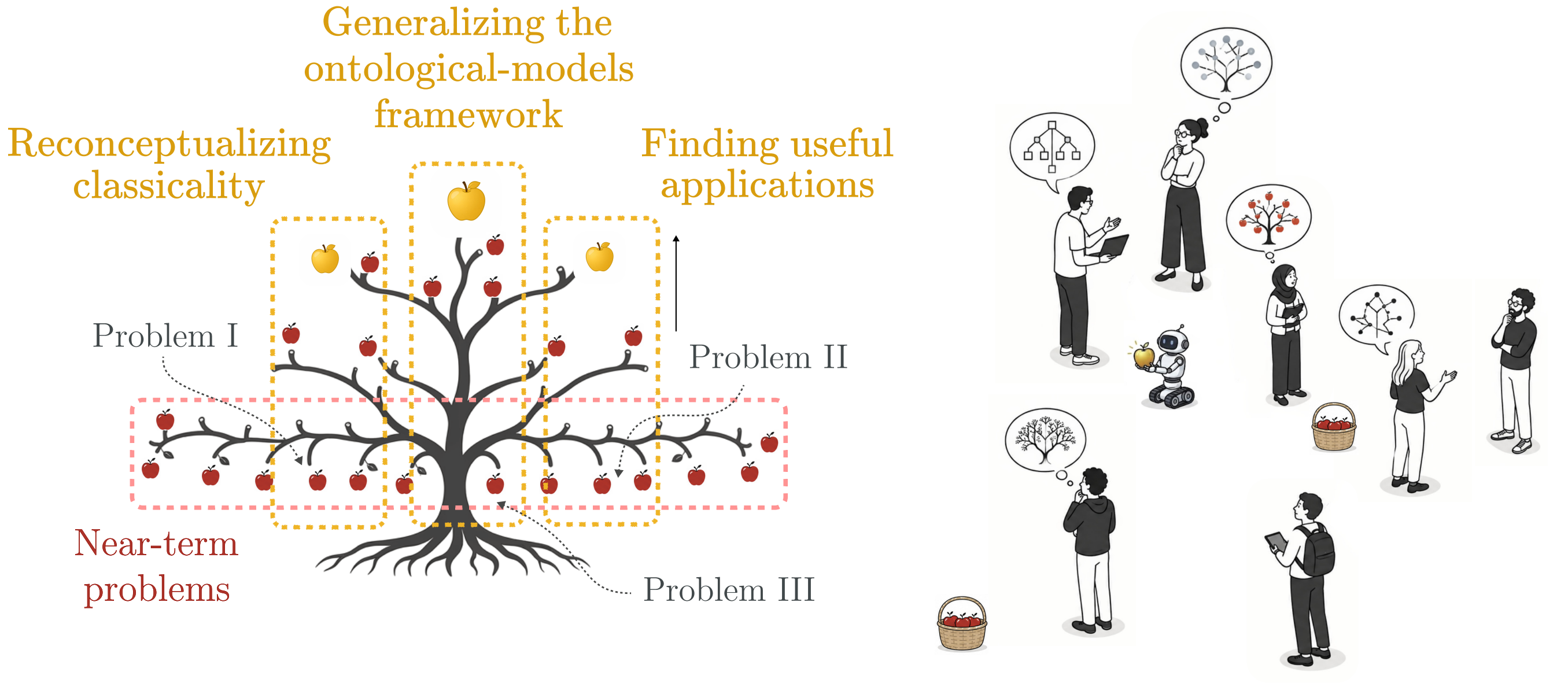}
    \caption{\textbf{Organizing research agenda.} (Left) The tree extends the metaphor of Fig.~\ref{fig:proposal} to the research agenda in generalized contextuality. Here, three long-term, open-ended goals organize the field's agenda: the reconceptualization of a notion of classicality (Sec.~\ref{subsubsec:reconceptualization}), the move toward a framework that separates causal from inferential content while preserving Leibniz's principle (Sec.~\ref{subsubsec:gen_con_interpretations}), and a precise understanding of the ways in which departures from classical explainability can prove useful for quantum applications (Sec.~\ref{subsubsec:applications}). Problems~I, II, III, and~IV, discussed in Sec.~\ref{subsec:program-to-problems}, are examples of near-term problems that trace to one of these overarching goals.  (Right) Based on the solved problems the community can then reassess the overall goals, governance decisions, and propose refinements to the database's formulation and organization. } 
    \label{fig:agenda_context}
\end{figure*}

We stress that the agenda presented below is not ``set in stone''. The community should periodically reassess and refine it, following the cyclical process described in Sec.~\ref{subsec:perspective}. Notwithstanding, here we propose three long-term goals, illustrated in Fig.~\ref{fig:agenda_context}, for generalized noncontextuality: (i) reconceptualizing classicality, (ii) generalizing the ontological-models framework, and (iii) finding useful applications. These goals lie within one agenda: understanding classical explainability, or its failure. We separate them for convenience.

\subsubsection{Reconceptualization of classicality}\label{subsubsec:reconceptualization}

Conceptualization is a methodological task in every research field. It consists of the refinement of what a concept should (and should not) mean. Researchers refine concepts through debate, revision, formalization, and consensus-building. ``Classicality'' is one such concept undergoing a reconceptualization~\cite{zhang2026reassessing,ying2026contextualadvantageconclusiveexclusion,catani2023whyinterference,catani2022what,catani2023aspects,dariano2020classical,dariano2020classicality,rolino2025minimal,soltani2026decouplinglocal,DelSanto2025whichfeaturesof}. In its traditional sense, classicality  denotes the possibility of explaining a phenomenon within classical mechanics. Here, ``classical'' refers to Newtonian as well as to special- and general-relativistic mechanics. Within quantum theory, the most commonly considered view of classicality relates to forms of commutativity, or to the limit $\hbar \to 0$~\cite{landsman2017foundations,landsman2012mathematical,landsman2006between}. However, relative to the standards imposed by foundational work and by the advent of new quantum technologies, these notions have become too narrow and hard to apply to theories beyond quantum theory, to theory-independent settings, and to experiments that are now performed~\cite{mazurek2016experimental,giordani2023experimental,google2026quantumclassical,mazurek2021experimentally}.

Generalized-contextuality research began as an extension of Kochen--Specker noncontextuality~\cite{budroni2022kochen}. However, as the literature matured, partly under the influence of foundational work on epistemic approaches to interpreting quantum theory~\cite{leifer2014isthequantum,hardy1999disentangling,spekkens2007evidence} (see also Sec.~\ref{subsubsec:gen_con_interpretations}), the notion came to be viewed as a candidate for a universally applicable reformulation of classicality.  We highlight three reasons for this shift. 

The first reason is generality: generalized noncontextuality applies to many physical theories, including quantum, classical, and post-quantum theories~\cite{mazurek2021experimentally}, and to fragments of these~\cite{schmid2025shadowssubsystemsof,selby2023accessible,zhang2026reassessing,zhang2026quantifiers}. Advances in understanding the generality of Spekkens' notion of noncontextuality consist of applying it within ever more encompassing frameworks and to an ever wider range of processes~\cite{soltani2026decouplinglocal}.

The second reason is subsumption: generalized noncontextuality encompasses several other notions of classicality. Examples include Liouville mechanics~\cite{bartlett2012reconstruction}, Gaussian subtheories of quantum theory~\cite{bartlett2012reconstruction}, positive quasiprobability representations~\cite{spekkens2008negativity,schmid2024structuretheorem,schmid2024kirkwood,wagner2025structuretheoremcomplexvaluedquasiprobability}, classical mechanics~\cite[Supp. Mat. A]{lostaglio2020certifying}, Leggett--Garg macrorealism~\cite{schmid2024reviewreformulation}, Kochen--Specker noncontextuality~\cite{spekkens2005contextuality,kunjwal2015from,kunjwal2019beyondcabello}, odd-dimensional Clifford subtheories of quantum theory~\cite{schmid2022uniqueness,lillystone2019contextuality}, and quantum Darwinism~\cite{baldijao2021emergence}. Comparing other established notions of classicality with generalized noncontextuality would extend this list.

The third reason is stringency. Many phenomena have reputations for epitomizing quantum physics: discreteness, superposition and coherence~\cite{spekkens2007evidence,catani2023whyinterference,catani2023aspects,wagner2024inequalities}, wave-particle duality, uncertainty~\cite{catani2022what}, incompatibility~\cite{selby2023contextuality,tavakoli2020measurement}, the no-cloning principle~\cite{spekkens2007evidence}, and entanglement~\cite{plavala2024contextuality}. However, classical systems can exhibit or approximate many of these phenomena. For example, classical electromagnetism supports superpositions. Also, many entangled states admit of local hidden-variable models and so do not violate any Bell inequality~\cite{werner1989quantum,bowles2016genuinely,hirsch2016algorithmic,cavalcanti2016general,bowles2015local,hirsch2017betterlocalhidden,selzam2025discovering,augusiak2014local}. Such phenomena may qualify as quantum but not necessarily as nonclassical. In contrast, one may argue~\cite[Sec. 5.1]{catani2023whyinterference} that no system can violate a noncontextuality inequality while adhering to a classical explanation, just as none can violate a Bell inequality. Hence contextuality offers a stringent definition of nonclassicality~\cite{howard2014contextualitysupplies}. Identifying other noncontextual quantum phenomena would clarify how high this bar is.

These reasons support generalized noncontextuality as a candidate definition of classicality,  rather than  merely as a generalization of Kochen--Specker noncontextuality. We propose a long-term goal for this direction: to determine whether generalized noncontextuality captures the boundary between classical and nonclassical explanations. This task has three parts: the clarification of generalized noncontextuality's relationships with other notions of classicality, an understanding of which quantum phenomena are contextual, and the identification of settings in which generalized noncontextuality requires refinement. 

\subsubsection{Generalizing the ontological-models framework}\label{subsubsec:gen_con_interpretations}

Our second goal is to generalize the ontological-models framework. One motivation follows directly from the first goal. If generalized noncontextuality captures what it means for a phenomenon to admit a classical explanation, how does this criterion apply when processes compose in ways that go beyond the circuits considered in Sec.~\ref{subsec:background-contextuality}? In a circuit, an ontological model represents sequential and parallel composition of procedures by the corresponding compositions of stochastic maps~\cite{schmid2024structuretheorem}. Generalized process theories allow other forms of composition~\cite{selby2025generalisedprocesstheories}. The question is then what structure a classical representation must preserve in these settings. We return to this question in Sec.~\ref{sec:noncontextual-ontological-models}, where the quantum SWITCH illustrates the distinction between representing its output channels and representing the higher-order operation that produces them.

A different motivation arises once a classical explanation has been ruled out. What form could a realist explanation of those same phenomena take? In particular, could such an explanation retain the Leibnizian principle that motivated generalized noncontextuality, even though quantum theory admits no generalized noncontextual model within the standard framework~\cite{spekkens2005contextuality,schmid2024addressing}?

The causal-inferential program of Ref.~\cite{schmid2021unscramblingomelettecausationinference}, which helped motivate this research direction, takes up this question. Its starting point is to distinguish the causal and inferential content of a physical theory. One motivation for drawing this distinction comes from epistemic interpretations of quantum theory~\cite{leifer2014isthequantum,spekkens2015quasi}. An early example is \emph{Spekkens's toy theory}~\cite{spekkens2007evidence,hausmann2021consolidatingreviewspekkenstoy,catani2023whyinterference}.\footnote{The toy theory has been extended to a generalized probabilistic theory~\cite{baldijao2022quantumdarwinism,janotta2013generalized,garner2013framework}, studied within diagrammatic frameworks~\cite{backens2015complete,coecke2012spekkens,coecke2011phase}, and connected to the Clifford subtheory of quantum theory~\cite{pusey2012stabilizer,catani2017spekkens}.} In the toy theory, a restriction on what one can know about the underlying ontic state accounts for analogues of quantum phenomena such as no-cloning. One can say precisely which features of the explanation concern the physical system and which concern an agent's information about it. Jaynes saw the difficulty of drawing this distinction in quantum theory itself. He described realities of Nature and incomplete information about it as ``all scrambled up by Heisenberg and Bohr into an omelette that nobody has seen how to unscramble''~\cite{jaynes1990complexity,deronde2016unscrambling}.

Reference~\cite{schmid2021unscramblingomelettecausationinference} gives mathematical form to this distinction. A causal-inferential theory specifies how physical systems can influence one another, what inferences one can draw, and how the two are related. Together, these specify which predictions about an experiment are warranted by a proposed account of its causal processes. The distinction is familiar from causal modeling~\cite{pearl2009causality,wood2015lesson,ried2017quantumtoclassical}. Here, diagrammatic methods provide a common language in which to describe how causal processes compose, how inferences compose, and how the two interact~\cite{coecke2017picturing,abramsky2004categorical,schmid2021unscramblingomelettecausationinference}. When causation and inference take their conventional classical forms, one recovers the standard ontological-models framework. The open problem is to find a causal-inferential theory that reproduces quantum predictions and explains operational equivalences in accordance with Leibniz's principle~\cite{spekkens2019ontologicalidentityempiricalindiscernibles,schmid2021unscramblingomelettecausationinference}. The success of the toy theory~\cite{spekkens2007evidence,catani2017spekkens,catani2023whyinterference,hausmann2021consolidatingreviewspekkenstoy} gives some reason to expect the quantum state to play an epistemic role in such an account. Taking the quantum state to be epistemic, however, does not by itself evade the no-go theorem within the standard framework.

A related approach revisits the assumption that an underlying physical state is a point in a space. The framework proposed in Ref.~\cite{catani2026bellgo} draws on point-free topology and takes the basic elements of reality to be \emph{records}, which can be shared across incompatible measurement contexts. In a Bell scenario, these records support a common-cause explanation of correlations attaining the quantum CHSH bound, with local causality formulated in terms of records. This construction illustrates how revising the ontology can preserve an explanatory principle even where the standard framework rules out a locally causal model. Whether an ontology of records can likewise explain the operational equivalences at issue in preparation contextuality remains open.

Of the three goals, generalizing the ontological-models framework is the most open-ended and conceptually demanding. A major challenge is the mathematical formalization of a viable alternative itself. For each proposed generalization, one must specify how to mathematically represent preparations, transformations, and measurements, how their representations compose, and what operational equivalence requires of them. Category theory, particularly its diagrammatic formulations, provides a language for posing these questions precisely~\cite{awodey2006category,abramsky2004categorical,coecke2017picturing}. Progress will also require connecting research programs that have developed related mathematical tools in pursuit of different aims. Categorical reconstructions of quantum theory, process theories, and work on higher-order operations offer ways to describe a wider range of physical processes and their composition~\cite{selby2021reconstructing,selby2025generalisedprocesstheories,wilson2026quantumsupermapsare}. In parallel, work on causal modeling and the experimental analysis of causal structure asks which physical influences can be inferred from observed statistics and how those inferences can be tested~\cite{wood2015lesson,ried2017quantumtoclassical,wolfe2019inflation,daley2022experimentally,chaves2021causal}. A question at the intersection of these programs, particularly relevant to the causal-inferential approach, is how a formal account of physical processes and their composition constrains the inferences one can draw from an experiment~\cite{leifer2013towards,schmid2021unscramblingomelettecausationinference}.

\subsubsection{Finding useful applications}\label{subsubsec:applications}

The third goal concerns the usefulness of nonclassicality. Advances in quantum foundations, such as Bell's theorem, can offer practical applications. The same applies to generalized contextuality: it can yield advantages in operational tasks, including the benchmarking of devices' nonclassicality. This goal comprises two themes: \emph{witnessing} contextuality, that is, certifying it from observed statistics, and casting contextuality as a resource for quantum advantage. We close with an outlook that, arguably, goes beyond quantum foundations. 

Researchers have developed techniques for witnessing contextuality~\cite{schmid2018all,chaturvedi2021characterising,schmid2024noncontextualityinequalitiespreparetransformmeasurescenarios,selby2024linear,tavakoli2021bounding,wagner2024inequalities,hazra2026efficient,zhang2026quantifiers}. The methods range from noncontextuality inequalities amenable to direct experimental tests~\cite{mazurek2021experimentally,mazurek2016experimental,giordani2023experimental} to certifications of nonclassicality under minimal assumptions about the experimental devices~\cite{rossi2026theoryagnosticnonclassicalitycertificationintegrated}. Other methods enhance the witnesses' robustness to noise~\cite{pusey2018robust,selby2024linear,khoshbin2024alternative,rossi2023contextuality,fonseca2025robustness}. Still others close, or at least identify, contextuality tests' loopholes~\cite{pusey2019contextuality,schmid2025shadowssubsystemsof,selby2023accessible,gitton2024system}. Experimentalists have implemented these tests on low-dimensional systems~\cite{spekkens2009preparation,mazurek2016experimental,mazurek2021experimentally,zhan2017experimental,zhang2019experimental,giordani2023experimental,zhang2026newparadigmentanglementcertification,gama2026experimentalinvestigationnonclassicalitysimplest}. Through these advances, tests become more sensitive, cheaper, and more robust. The advances also allow the scaling of tests  to high-dimensional systems and improve the tests' experimental implementation. In particular, \relativetomographysamplecomplexity~of Sec.~\ref{subsec:program-to-problems} concerns the cost of such tests.

The second theme is contextuality's resourcefulness, which calls for qualitative and quantitative analyses. A qualitative question asks which operational tasks require contextuality, i.e., in which tasks quantum theory outperforms every noncontextual model, and which feature of the task underlies the advantage. Researchers have addressed this question in several  domains: quantum computation~\cite{schmid2022uniqueness,shahandeh2021quantumcomputational}, state discrimination~\cite{schmid2018contextual,flatt2022contextual,mukherjee2022discriminating,shin2021quantum}, interference~\cite{catani2023whyinterference,catani2022reply,catani2023aspects,giordani2023experimental}, measurement compatibility~\cite{selby2023contextuality,selby2023accessible,tavakoli2020measurement}, uncertainty relations~\cite{catani2022what}, metrology~\cite{lostaglio2020certifying}, thermodynamics~\cite{lostaglio2020certifying,comar2025contextuality,lostaglio2018quantum}, information processing and communication~\cite{spekkens2009preparation,chailloux2016optimal,ambainis2019parity,saha2019state,yadavalli2022contextuality,hameedi2017communication,fonseca2025robustness}, cloning~\cite{lostaglio2020contextual}, and broadcasting~\cite{jokinen2024nobroadcasting}. Qualitative advances show that the advantage survives devices' imperfections. 

One quantitative question asks how much of an advantage some amount of contextuality buys, another whether one can convert contextuality from one form into another, like entanglement. Answering the quantitative questions requires a resource theory of generalized contextuality~\cite{coecke2016mathematical,chitambar2019quantum}. Although researchers have taken initial steps~\cite{catani2026resource,duarte2018resource,wagner2023using,zhang2026reassessing}, such a theory remains to be established. Formulating it would serve two goals: the present one, by quantifying contextuality's link to advantage, and the first one (Sec.~\ref{subsubsec:reconceptualization}), by sharpening the notion of classicality. The two themes specify the third goal. Nonclassicality, as captured by generalized contextuality, should become a certified and quantified resource. Experimentalists should witness the resource, and theorists should tie it to the advantages that quantum devices offer.

Of the open problems centered on generalized contextuality, many fall within quantum
foundations. Additionally, one may search for contextuality in other subfields of quantum science: condensed matter, chemistry, high-energy physics, nuclear physics, etc. For instance, could a quantum chemist apply contextuality theory to a molecule? If so, then what could contextuality reveal about molecules? If not, could quantum-foundations scientists expand their contextuality studies to accommodate chemists’ settings and experimental capabilities? This investigation may inform not only other fields, but also quantum foundations, by concretizing abstract theory~\cite{yungerhalpern2017toward}.

\subsection{Near-term curated problems}
\label{subsec:program-to-problems}

Translating a research agenda into near-term problems requires intellectual work. We assign this work to humans.\footnote{To reiterate a point made in Sec.~\ref{sec:intro}, this assignment is a matter of choice (and perhaps of near-term AI's limitations) rather than any fundamental constraint. We are aware of no argument that AI agents cannot, in principle, undertake such an endeavor autonomously. We return to this point in Sec.~\ref{sec:shortcomings}.} We now present example problems within the three research-agenda goals. The examples illustrate the problems in \opencontext~that seem suited to human-AI collaborations.

\subsubsection{The Wigner-positive subtheory}

\newcommand{\wignernoncontextual}{\hyperlink{op:wigner-noncontextual}{\color{color_scheme}{\textsc{Problem I}}}}

\newcommand{\wignerentropy}{\hyperlink{op:wigner-prob}{\color{color_scheme}{\textsc{Problem II}}}}

While generalized noncontextuality is well-understood within the discrete-variable (DV) setting, its extension to continuous variables (CVs) is  underdeveloped. One can define, quantify, and experimentally observe Kochen--Specker contextuality in CV settings~\cite{barbosa2022continuous,badbaria2026rigorouscharacterizationcontinuousvariablequantum}.  In these well-specified scenarios, Kochen--Specker contextuality is equivalent to the Wigner function's negativity~\cite{booth2022contextuality}. Establishing an analogous result about generalized contextuality is harder for two reasons. First, researchers have proposed many CV definitions of generalized contextuality~\cite{jokinen2026generalisedcontextualitycontinuousvariable,haferkamp2021equivalencecontextualitywignerfunction}. Second, generalized noncontextuality requires only  some quasiprobability representation to be positive, not necessarily the Wigner function~\cite{spekkens2008negativity,schmid2024structuretheorem}. Still, generalized contextuality and Wigner negativity are related in DV~\cite{schmid2022uniqueness} and seem to be in some CV settings~\cite{haferkamp2021equivalencecontextualitywignerfunction}.

We now define the setup of our first example problem. A \emph{fragment} of a theory consists of a subset of the theory's preparations and measurements~\cite{schmid2025shadowssubsystemsof,schmid2024kirkwood}. Call a prepare-and-measure fragment of quantum theory a \emph{CV quadrature fragment} if its preparations are of single-mode bosonic states and its measurements are of quadratures. The measurements include any classical post-processing of their outcomes. Let $\mathcal{S}$ denote a set of single-mode states. Denote by $\mathbb{PM}_{\rm CVQ}(\mathcal{S})$ the CV quadrature fragment whose preparations are the convex mixtures of states in $\mathcal{S}$ and whose measurements are the quadrature measurements. Let $\mathcal{W}_+$ denote the set of the single-mode states whose Wigner functions~\cite{wigner1932onthequantum} are nonnegative. We call $\mathbb{PM}_{\rm CVQ}(\mathcal{W}_+)$ the Wigner-positive fragment. With that, we are ready to state the following problem~\cite{opencontexts-problem-1}:

\begin{openproblembox}{\hypertarget{op:wigner-noncontextual}{Problem I: The Wigner-positive subtheory}}
\vspace{0.25cm}
{\parbox[t]{\dimexpr\linewidth\relax}{%
Let $\rho$ denote a single-mode CV state. Adjoining $\rho$ to $\mathcal{W}_+$ yields the CV quadrature fragment $\mathbb{PM}_{\mathrm{CVQ}}(\mathcal{W}_+\cup\{\rho\})$. Decide whether this fragment is contextual, according to each of the proposed definitions of generalized contextuality in Refs.~\cite{haferkamp2021equivalencecontextualitywignerfunction,jokinen2026generalisedcontextualitycontinuousvariable}, for every Wigner-negative $\rho$. Equivalently, decide whether the equivalence
\begin{align*}
\mathbb{PM}_{\mathrm{CVQ}}\bigl(\mathcal{W}_+\cup\{\rho\}\bigr)
&\text{ is generalized-noncontextual}
\\&\Longleftrightarrow\quad
\rho\in\mathcal{W}_+
\end{align*}
holds for every $\rho$.
}}\par
\end{openproblembox}

Solving \wignernoncontextual~would test the proposed CV definitions of generalized contextuality~\cite{haferkamp2021equivalencecontextualitywignerfunction,jokinen2026generalisedcontextualitycontinuousvariable}. An affirmative answer would also establish an equivalence between generalized contextuality and Wigner negativity in CV quadrature fragments. Problems about Wigner quasiprobability representations alone would then bear on contextuality and, through it, on classicality. This prospect motivates our second problem, which concerns the Wigner-entropy bound~\cite{VanHerstraetenCerf2021Wigner,VanHerstraetenJabbourCerf2023Majorization}, a lower bound on an entropy of the Wigner-positive states. We pose the problem in light of recent advances in the corresponding literature. If the equivalence holds, the bound might then serve as a contextuality inequality, connecting contextuality with entropic uncertainty relations. 

\subsubsection{The Wigner-entropy bound}

We first define the entropy that the bound concerns. Consider a single-mode continuous-variable (CV) bosonic system with quadratures ${x}$ and ${p}$. A state $\rho$ of the system has a Wigner quasiprobability representation $W_{\rho}(x,p)$~\cite{wigner1932onthequantum,FerrieEmerson2008} on phase space $(x,p) \in \mathbb{R}^2$. Unlike a  probability distribution, $W_{\rho}$ may  assume  negative  values. The states for which it does  not are the  \emph{Wigner-positive}  states, which form the set  $\mathcal{W}_+$. Let $\rho \in \mathcal{W}_+$. We call the differential Shannon entropy of $W_{\rho}$,
\begin{equation}\label{eq:Wigner_entropy}
h(W_{\rho}) := -\int W_{\rho}(x,p) \ln W_{\rho}(x,p) \, \mathrm{d}x\, \mathrm{d}p,
\end{equation}
the \emph{Wigner entropy} of $\rho$~\cite{VanHerstraetenCerf2021Wigner}. 

Researchers have proposed several  extensions of this functional to arbitrary states~\cite{cerf2024complex,DeBoer2025,upadhyaya2026majorization}.  The Wigner entropy $h(W_{\rho})$  remains constant  under Gaussian transformations (displacements, rotations, and squeezing). The  uncertainty principle forbids $W_{\rho}$ from concentrating arbitrarily sharply in phase space. These two facts lead one to expect a state-independent lower bound on $h(W_{\rho})$. Researchers therefore conjectured the bound~\cite{VanHerstraetenCerf2021Wigner}:
\begin{equation}
h(W_{\rho}) \;\geq\; \ln (\pi) + 1 \qquad \forall\, \rho \in \mathcal{W}_+,
\end{equation}
which Gaussian pure states saturate. These states are the theory's natural minimum-uncertainty states and, by Hudson's theorem, the only pure Wigner-positive states~\cite{Weedbrook2012}. 
Recent work has shown, however, that this bound is not universally valid~\cite{he2026wigner,liu2026radial,van2026wigner}. Had it held, the bound would have strengthened  the Bia\l{}ynicki-Birula--Mycielski entropic uncertainty relation~\cite{BialynickiBirulaMycielski1975}. Let $\rho_x \coloneqq \braket{x | \rho | x}$ and $\rho_p \coloneqq \braket{p | \rho | p}$ denote the marginal position and momentum distributions. The relation reads
\begin{equation}
h(\rho_x) + h(\rho_p) \geq \ln (\pi) + 1.
\end{equation}
If $\rho \in \mathcal{W}_+$, the Wigner entropy $h(W_{\rho})$ lower-bounds the sum of the marginal entropies, by the differential Shannon entropy's subadditivity. 

Researchers have proved the conjectured bound for restricted sets of states: passive states~\cite{VanHerstraetenCerf2021Wigner}, Wigner-positive mixtures of the first three Fock states~\cite{VanHerstraetenJabbourCerf2023Majorization}, mixed states on the $\{\ket{0},\ket{1}\}$ Fock subspace~\cite{QianGagatsos2024}, mixtures of Fock states~\cite{vanbever2021}, beam-splitter states~\cite{PostBeamSplitter2024}, and states with purities below $2/e$~\cite{purity2026}. An extension of the Wigner-entropy conjectured bound replaces the Wigner entropy with differential Rényi entropies \begin{equation}
h_{\alpha} (W_{\rho}) = \frac{1}{(1- \alpha)} \ \ln \int W_{\rho} (x,p)^\alpha \, \mathrm{d}x \, \mathrm{d}p, 
\end{equation}
where $\alpha \in (0,1) \cup (1, \infty)$. If $\alpha \ge 2$, the extension holds, and only pure Gaussian states minimize $h_{\alpha} (W_{\rho})$~\cite{DiasPrata2023}; if $0<\alpha<2$, it fails~\cite{liu2026radial,van2026wigner}. For a single fermion, the analog of the even more general Wigner-majorization conjecture has been proven~\cite{CerfHaas2025}.

The counterexamples~\cite{he2026wigner,liu2026radial,van2026wigner} place the Wigner entropy's infimum below $\ln (\pi) + 1$, which is every Gaussian pure state's Wigner entropy. The infimum's value remains unknown.

Three observations motivate our second problem: the connections between Kochen--Specker noncontextuality and Wigner positivity in the CV domain~\cite{booth2022contextuality} and between generalized noncontextuality and Wigner positivity within the setting described in Ref.~\cite{haferkamp2021equivalencecontextualitywignerfunction}; the relationship between generalized noncontextuality and Gaussian subtheories of quantum theory~\cite{bartlett2012reconstruction}; and the conjectured bound's failure. We therefore pose the following problem~\cite{opencontexts-problem-2}.

\begin{openproblembox}{\hypertarget{op:wigner-prob}{Problem II: The Wigner-entropy bound}}
\vspace{0.25cm}
{\parbox[t]{\dimexpr\linewidth\relax}{%
Let $\mathcal{W}_+$ denote the set of states $\rho$ of a single-mode continuous-variable (CV) bosonic system whose Wigner function $W_{\rho}$ is nonnegative, meaning that $W_\rho(x,p) \geq 0$ for all $(x,p) \in \mathbb{R}^2$. For $\rho \in \mathcal{W}_+$, define the Wigner entropy
\begin{equation}
h(W_\rho) \coloneqq -\int W_\rho \ln W_\rho \, \mathrm{d}x \, \mathrm{d}p,
\end{equation}
and let
\begin{equation}
b_\star \coloneqq \inf_{\rho \in \mathcal{W}_+} h(W_\rho)
\end{equation}
denote the infimum of the Wigner entropy over $\mathcal{W}_+$. The infimum obeys~\cite{DiasPrata2023,he2026wigner,liu2026radial,van2026wigner}
\begin{equation}
\ln(2\pi) < b_\star < \ln(\pi) + 1.
\end{equation}
Calculate the value of $b_\star$.
}}\par
\end{openproblembox}

Solving \wignerentropy~would advance the first research-agenda goal (Sec.~\ref{subsubsec:reconceptualization}), for three reasons. First, progress on this problem might clarify the Wigner entropy's properties. Such progress would interest researchers who study CV Wigner representations. Second, if the bound $h(W_{\rho}) \geq b_\star$ is a contextuality inequality, as an affirmative answer to \wignernoncontextual~would suggest, it would connect generalized contextuality with entropic uncertainty relations~\cite{Coles2017,hertz2019continuous}. Researchers have linked contextuality to the nonclassicality that uncertainty relations capture~\cite{catani2022what}, which supports a general relationship between generalized noncontextuality and uncertainty relations. Progress toward this relationship requires a link between generalized noncontextuality and  quasiprobability representations' positivity, which would extend Refs.~\cite{spekkens2008negativity,schmid2024structuretheorem,wagner2025structuretheoremcomplexvaluedquasiprobability} into the CV setting. Third, the bound's being a contextuality inequality might suggest a link between contextuality and majorization in phase space~\cite{vanbever2021,VanHerstraetenJabbourCerf2023Majorization}. Majorization relations cast the uncertainty principle as an ordering of Wigner functions, although the vacuum does not majorize every Wigner-positive state~\cite{liu2026radial,van2026wigner}.

\subsubsection{Indefinite causality}
\label{sec:noncontextual-ontological-models}

Progress toward the second research-agenda goal (Sec.~\ref{subsubsec:gen_con_interpretations}) faces a bottleneck: quantum theory allows for processes in which operations appear to occur in no definite order~\cite{chiribella2008transforming,chiribella2013quantum,taranto2025higherorderquantumoperations,costa2026indefinitequantumcausality}. The simplest and most studied of such processes is the quantum SWITCH~\cite{costa2026indefinitequantumcausality,chiribella2013quantum}. 

A higher-order quantum operation is a map whose inputs and output are quantum channels~\cite{taranto2025higherorderquantumoperations}. Let $\mathcal{B}(\mathcal{H})$ denote the set of bounded operators on a Hilbert space $\mathcal{H}$. The quantum SWITCH $\mathcal{S}$ is a higher-order quantum operation that accepts two quantum channels $A,B:\mathcal{B}(\mathcal{H}) \to \mathcal{B}(\mathcal{H})$ and outputs a quantum channel $\mathcal{S}(A,B):\mathcal{B}(\mathbb{C}^2\otimes \mathcal{H}) \to \mathcal{B}(\mathbb{C}^2\otimes \mathcal{H})$. Let $\sigma$ denote a state of a single-qubit control system and $\rho$ a state of the original system. The output channel acts as
\begin{equation}\label{eq:qswitch}
    \mathcal{S}(A,B)[\sigma \otimes \rho] := \sum_{ij} \mathsf{S}_{ij} \, (\sigma \otimes \rho) \, \mathsf{S}_{ij}^\dagger. 
\end{equation}
Let $\{\mathsf{A}_i\}_i$ and $\{\mathsf{B}_j\}_j$ denote Kraus representations of $A$ and $B$, respectively. The Kraus operators $\mathsf{S}_{ij}$ of $\mathcal{S}(A,B)$ are
\begin{equation}
    \mathsf{S}_{ij} := \vert 0 \rangle \langle 0 \vert \otimes \mathsf{B}_j \mathsf{A}_i + \vert 1 \rangle \langle 1 \vert \otimes \mathsf{A}_i \mathsf{B}_j.
\end{equation}

The control's state determines the order in which the quantum SWITCH applies $A$ and $B$. We call such an order a \emph{causal order}. Assume for simplicity that $A$ and $B$ are unitary channels. If the control's state is $\ket{0}$, the SWITCH applies $A$ first and $B$ second. If the control's state is $\ket{1}$, the SWITCH applies $B$ first and $A$ second. If $\sigma$ is a mixture of these two states, the SWITCH implements a probabilistic mixture of these possibilities~\cite{araujo2015witnessing}. If $\sigma$ is coherent relative to the computational basis, the SWITCH appears to superpose the two causal orders~\cite{branciard2015simplest,ebler2018enhanced,araujo2017quantum}, exhibiting  indefinite causal order~\cite{costa2026indefinitequantumcausality}.

The quantum SWITCH challenges one of the goals of Sec.~\ref{subsubsec:gen_con_interpretations}. The goal requires a formulation of quantum theory that separates causal from inferential content, but the SWITCH's causal structure appears indefinite. Despite initial formalizations~\cite{kunjwal2025nonclassicalitycorrelationscausalorder,shrapnel2018causationdoesnot}, it remains unclear whether generalized noncontextuality defines classicality for such a process. 

A complete formalization requires a framework for indefinite causality. Researchers are currently developing such frameworks within operational-probabilistic theories and process theories~\cite{selby2025generalisedprocesstheories,wilson2026quantumsupermapsare}. Therefore, most questions about the SWITCH's classicality depend on unfinished formalisms.

\newcommand{\switchnoncontextuality}{\hyperlink{op:switch-noncontextuality}{\color{color_scheme}{\textsc{Problem III}}}}

One question about the SWITCH requires no such formalism. Consider fixing $A$ and $B$. The resulting output $\mathcal{
S}(A,B)$ is a channel. Existing techniques can test whether a fragment that contains such channels admits of a generalized noncontextual model, which is the basis of \switchnoncontextuality~stated below~\cite{opencontexts-problem-3}.

\begin{openproblembox}{\hypertarget{op:switch-noncontextuality}{Problem III: Noncontextual SWITCH}}
\vspace{0.25cm}
{\parbox[t]{\dimexpr\linewidth\relax}{
Let \(\mathcal{S}\) denote the quantum SWITCH, the map that accepts channels \(A,B:\mathcal{B}(\mathcal{H})\to\mathcal{B}(\mathcal{H})\), with Kraus representations \(\{\mathsf{A}_i\}_i\) and \(\{\mathsf{B}_j\}_j\), and outputs the channel that maps a control-qubit state \(\sigma\) and a system state \(\rho\) to
\begin{align}
  \mathcal{S}(A,B)[\sigma\otimes\rho] := \sum_{ij} \mathsf{S}_{ij}\,(\sigma\otimes\rho)\,\mathsf{S}_{ij}^{\dagger},
\end{align}
where
\begin{align}
    \mathsf{S}_{ij} := \ket{0}\!\bra{0}\otimes \mathsf{B}_j\mathsf{A}_i + \ket{1}\!\bra{1}\otimes \mathsf{A}_i\mathsf{B}_j.
\end{align}
Fix a prepare-transform-measure fragment that contains:
\begin{enumerate}
    \item[(i)] control states coherent relative to the computational basis,
    \item[(ii)] multielement sets \(\{A\}\) and \(\{B\}\) of input channels, 
    \item[(iii)] the resulting channels \(\{\mathcal{S}(A,B)\}\),
    \item[(iv)] effects sufficient for evaluating  a causal witness that can certify indefinite causal order.
\end{enumerate}
Does this fragment admit of a generalized noncontextual model? If so, can we find one such fragment that reproduces a useful scenario from the literature?
}}\par
\end{openproblembox}

\switchnoncontextuality~supports the second research-agenda goal (Sec.~\ref{subsubsec:gen_con_interpretations}) of finding a framework that separates causal from inferential content. A generalized noncontextual model is a classical model in which seemingly nonclassical features arise from epistemic restrictions. If such a model accommodates the quantum SWITCH, epistemic restrictions would explain the apparent indefiniteness of the causal order. Epistemically restricted models might then explain other phenomena that seem to lack causally ordered explanations. If no such model exists, the quantum SWITCH is a target for such a framework. Solving the problem may also help establish whether  the map $\mathcal{S}$ is classical under a criterion akin to generalized noncontextuality. 

One might pose the question of the map's classicality within generalized process theories~\cite{selby2025generalisedprocesstheories}, which describe processes that compose in more  general ways than circuits do. One goal is to understand how generalized noncontextuality extends to this broader setting, including which constraints a noncontextual representation should satisfy to respect the compositional structure of such theories. Higher-order process theories provide one setting within this framework, and the quantum SWITCH offers a concrete example through which to begin exploring these questions. The present problem thus provides a first step toward extending noncontextuality to broader compositional settings, contributing to the goal outlined in Sec.~\ref{subsubsec:gen_con_interpretations}.

\subsubsection{Sample complexity}
\label{sec:useful-applications}

The third research-agenda goal (Sec.~\ref{subsubsec:applications}) concerns practicality.  Here, a major goal is strengthening the connection between the framework and experimentation, on which any application ultimately rests. Researchers have reported fewer generalized-contextuality experiments than Bell and Kochen--Specker experiments~\cite{mazurek2016experimental,mazurek2021experimentally,giordani2023experimental,spekkens2009preparation,zhan2017experimental,zhang2019experimental,zhang2026newparadigmentanglementcertification,gama2026experimentalinvestigationnonclassicalitysimplest,rossi2026theoryagnosticnonclassicalitycertificationintegrated}.

One question concerns  the complexity of implementing a contextuality test. Generalized-contextuality tests can close loopholes in Kochen--Specker tests~\cite{pusey2019contextuality,schmid2025shadowssubsystemsof,selby2023accessible,gitton2024system}, and can be robust to noise~\cite{pusey2018robust,fonseca2025robustness,selby2024linear,khoshbin2024alternative,rossi2023contextuality}. Yet developments in generalized-contextuality experimentation concern low-dimensional examples. How these tests scale remains unclear.

Contextuality tests pose two difficulties. First, experimentalists must verify the operational equivalences in the definition of generalized noncontextuality (Sec.~\ref{subsec:background-contextuality}), which requires tomography~\cite{pusey2019contextuality,schmid2025shadowssubsystemsof}. One option is theory-agnostic tomography, in which one assumes only that some generalized probabilistic theory (GPT) describes the experiment. Experimentalists have demonstrated this option on a photon's polarization degree of freedom~\cite{mazurek2021experimentally} and a three-level photonic system~\cite{grabowecky2022experimentally}. If one assumes quantum theory, another option is self-consistent tomography, in which one characterizes preparations and measurements jointly, without calibrated devices~\cite{Nielsen2021}. 

Second, assessing self-consistent tomography's output is difficult. Even tomographically complete statistics fix the reconstructed operators only up to gauge transformations. A sample-complexity analysis yields the number of samples needed for a target accuracy and so requires an accuracy criterion. The criterion must not depend on the choice of gauge. For example, one can minimize the distance between the reconstructed and true operators over gauges, which may be computationally demanding. Alternatively, one can benchmark the tomography and the noncontextuality test jointly, through a certification task whose verdict depends on no gauge.

Entanglement certification with uncharacterized devices is such a task~\cite{zhang2026newparadigmentanglementcertification, zhang2026complexity}. Consider two parties, $A$ and $B$. Each holds a system whose Hilbert space has a known dimensionality $d$. The two systems occupy a joint state $\rho^{AB}$. Party $A$ measures its system with an uncharacterized device: given a setting $x$, the device yields an outcome $a$, which an unknown effect $M^A_{a|x}$ represents. Party $B$'s setting $y$, outcome $b$, and effect $M^B_{b|y}$ are defined analogously. The outcomes occur with the probabilities
\begin{equation}
p(a,b|x,y)
=
\operatorname{Tr}\!\left[
\left (M^A_{a|x}\otimes M^B_{b|y} \right)\rho^{AB} 
\right].
\end{equation}
Each party's effects obey linear relations, called \emph{operational identities}. Let $\mathcal{NC}$ denote the \emph{noncontextual polytope}: the set of the probability distributions $p$ that admit local ontological models whose response functions (Sec.~\ref{subsec:background-contextuality}) obey the operational identities. If $\rho^{AB}$ is separable, $p$ lies in this polytope, so $p\notin\mathcal{NC}$ certifies entanglement. Neither the operational identities nor the certification depends on any tomographic gauge. Finite data introduces uncertainty in the estimates of the probabilities and of $\mathcal{NC}$, as one infers operational identities from data. The test's error guarantees, that is, the bounds on its false-positive and false-negative probabilities, must hold despite both uncertainties. 

Let $\Vert \cdot \Vert_1$ denote the trace norm. We quantify the entanglement of a state $\rho$ with the trace distance to the nearest separable state $\sigma$: 
\begin{equation}
E_{\mathrm{tr}}(\rho):=\min_{\sigma\,\text{separable}}\ \frac12\|\rho-\sigma\|_1.
\end{equation}
We assume that the parties receive independent, identical copies of $\rho^{AB}$; that the devices are stationary and memoryless; and that each party's measurements are tomographically complete, as is required to infer operational identities. The measurements must also suffice for certifying every state that obeys $E_{\mathrm{tr}}(\rho^{AB})\geq\gamma$, for a threshold $\gamma > 0$, in the exact-data limit~\cite{zhang2026complexity}. We propose the following problem~\cite{opencontexts-problem-4}:

\begin{openproblembox}{\hypertarget{op:relative-tomography-sample-complexity}{Problem IV: Sample complexity}}
\vspace{0.25cm}
{\parbox[t]{\dimexpr\linewidth\relax}{%
In the setting above, what is the minimum total number of copies of $\rho^{AB}$ required for a protocol returning either $\mathsf{certify}$ or $\mathsf{inconclusive}$ to satisfy, for a given error probability $\delta$,
\begin{equation}
\begin{aligned}
\Pr(\mathsf{certify})&\leq\delta
&&\text{if }p\in\mathcal{NC},\\
\Pr(\mathsf{certify})&\geq1-\delta
&&\text{if }E_{\mathrm{tr}}(\rho^{AB})\geq\gamma,
\end{aligned}
\end{equation}
when the operational identities defining $\mathcal{NC}$ must be inferred from the same finite experimental data? How does this number scale with $d$, $\gamma$, $\delta$, and the number of distinct local effects, counting all copies used to infer the identities?
}}\par
\end{openproblembox}

When the exact identities are supplied independently, suitable local projective measurement families give an optimal cost of $\Theta_d[\gamma^{-2}\log(1/\delta)]$ copies at fixed $d$~\cite{zhang2026complexity}. The additional cost of inferring those identities, while accounting for their statistical uncertainty, remains open. Resolving \relativetomographysamplecomplexity~would clarify the experimental resources needed for a concrete application of generalized noncontextuality.

\providecommand{\kishor}[1]{\leavevmode{\color{olive}[\textbf{KB:} #1] }}
\providecommand{\addkishor}[1]{\leavevmode{\color{teal}#1}}

\section{Discussion and outlook}\label{sec:discussion-outlook}

AI-assisted research will likely persist. Discussions about whether researchers should use AI tools must thus be complemented by efforts to understand \textit{how} they should do so. Which novel modes of research do these tools enable? How can they accelerate research? How can research communities adapt to them ethically? Inspired by related initiatives, mostly in mathematics, we propose a mode of collaboration between skilled human researchers and AI centered on a database of open problems, organized through agendas developed by research communities. This database is shared openly, so that humans, with (or without) AI's support, can tackle its problems and report progress continuously---similar to how \href{https://github.com/}{\texttt{GitHub}} supports collaborative coding. We also advocate for  supporting practices,  such as attributing credit to researchers who pose research questions. 

Having clarified our proposal and the infrastructure supporting it, we now conclude by discussing how human-AI collaboration differs across disciplines and why human participation remains an integral part of the research process. We also discuss broader challenges posed by human-AI collaboration in research that go beyond the scope of this proposal. Finally, we discuss the proposal's limitations, and provide recommendations for future research directions.

Human-AI collaborations will likely differ across disciplines. As discussed in Sec.~\ref{sec:intro}, mathematics constitutes a favorable case for AI assistance, since (i) proof assistants allow mathematical arguments to be written in a formal language and (ii) correctness can be checked mechanically, which makes a contribution's quality straightforward to  benchmark.\footnote{Yet, more subjective qualities, such as a proof's elegance or readability, have so far lagged behind frontier models' problem-solving capabilities.} Physics, except for highly formal theoretical subfields, presents a harder case. Physics is less formalized than mathematics, and physicists agree less on what a solution to some puzzles should look like. Many theories can be mathematically consistent, yet only experiments, numerical simulations, and philosophical interpretations can help adjudicate which of them better describes Nature. AI agents can thus accelerate progress within an established theoretical framework more readily than they can help discover new physics, which requires contact with the world beyond checks of internal consistency.\footnote{Such a limitation in the applicability of AI to research in the natural sciences may be overcome if AI systems become able to interact with the world directly and learn from it through experimentation, for instance by guiding autonomous robots and laboratories. We cannot predict when, or whether, this shift will occur, although such a perspective is endorsed by the ``modeling the world'' program within the subfield of embodied AI~\cite{fung2025embodiedaiagentsmodeling,duan2022survey}.} Briefly put, while formalized mathematical problems require little to no human input and AI systems can tackle problems mostly on their own, addressing physics problems currently requires humans as crucial mediators between AI and Nature.

Given these considerations, we contend that formulating frontier physics problems into an accessible series of tasks with which AI agents can be prompted---and whose outputs can then be improved and polished by skilled human researchers---constitutes a valuable competence that merits both credit and space in the literature. Physicists know viable idealizations for real measurement apparatuses, accessible parameter regimes, and mathematically consistent formalisms that Nature does not realize. With that expertise and intuition, skilled human researchers can pose questions that are not only solvable but also physically meaningful. AI systems, in turn, increasingly share this knowledge and master formal language, exhaustive literature search, mathematical and numerical tools, and rapid exploration of candidate derivations. They can thus assist with tasks that have, so far, consumed much of human researchers' time. Physics might therefore gain more from explicit (and possibly large-scale) human-AI collaboration than formal mathematics would.

Although the human-AI division of labor may change as AI capabilities evolve, there is reason to believe that human participation will remain integral to scientific research. As noted in Sec.~\ref{subsec:motivation}, AI agents may eventually excel at both formulating and solving research problems. Could this prospect make human participation dispensable? Two perspectives about the aims of science call for human involvement. First, one may regard developing human understanding of the natural world as a central aim of science, alongside the discovery of new results. Second, one may believe that research programs must be directed by human interests and values, since empirical facts alone cannot establish which questions merit investigation. Neither view precludes increasing automation of research activities, but each requires a baseline for human participation independent of AI's capabilities. However, one could also reject both these beliefs, in favor of a conception of science that is not human-centric. In this light, an ongoing role for humans in science becomes harder to defend.

Another crucial issue when discussing human-AI collaboration in research is scientific accountability. Humans bear responsibility for the AI-assisted claims they endorse. They must explain the evidence and the assumptions on which a claim rests, state the limits of their own understanding, and respond to objections and corrections. The rules of Sec.~\ref{subsec:coordination} and the practices of \thirdbox, both tailored to our case study, encode this responsibility: every contribution names a human who answers for it, a claimed solution that no contributor claims to understand fully does not solve a problem, and contributors declare whether their understanding of a claim is full or partial. These requirements establish standards for accountable human-AI collaboration. More broadly, responsibility of this kind gives human involvement a continuing purpose that does not depend on a fixed boundary between human and AI capabilities.

\subsection{Broader challenges}\label{subsec:broader_challenges}

The infrastructure through which researchers access AI deserves as much attention as the uses they put it to. This infrastructure raises concerns, some of which have already been described in  Sec.~\ref{subsec:ethics}. In what follows, we highlight three further concerns that we do not address in our proposal, because they call for decisions at the level of institutions and policy: data security, economic fairness, and the environmental footprint of AI.

On data security, research use of AI is currently widespread, but regulated by few coordinated guidelines. Most researchers appear to rely on a few commercial products, whose handling of user data they cannot easily verify. This dependency on few providers of frontier models, together with the lack of transparency about how these models are developed, is especially risky. Research institutions can have interests and incentives that are ``significantly misaligned''~\cite{avila2026severemisalignment} with those of such models' providers, which normally compete in the AI industry. Concentrating research use on a few providers therefore creates security risks for unpublished work and sensitive data, and leaves access subject to decisions outside the control of any research community. Because the provenance of AI-assisted outputs is often hard to trace, such reliance can also complicate the fair attribution of intellectual contributions, as the recent Navier--Stokes priority controversy illustrates~\cite{openai2026navierstokesrepo}. While our methodology is a step toward fairer credit attribution, capable open-source AI models might also mitigate these challenges, as they could help alleviate the misalignment between AI companies' incentives and research agendas. 

The second concern is economic fairness. As already discussed, uncoordinated individual subscriptions extend the waste identified in Sec.~\ref{subsec:motivation} and widen disparities between better-funded and under-funded groups. While initiatives like ours may help independent researchers contribute scientifically even without direct access to frontier models, at a global level, resource imbalances among research facilities in developed and developing countries might worsen an already unequal and unfair ecosystem of research output and publishing opportunity. Whether (costly) high-impact journals will raise their acceptance criteria to match what frontier AI models can achieve, or local incentives in some countries will remain rooted in publication volume and performance metrics, access to AI tools may add to the (already challenging) puzzle of making current research fairer. Again, access to open-source AI systems would grant scientists in structurally weaker regions the opportunity to be internationally competitive. Their implementation, however, remains a challenging prospect. High-performance computing offers a precedent for mitigating unequal access to frontier models. Many researchers access supercomputers through publicly funded and governed facilities, and an analogous resource could broaden access to high-performing AI models. Initiatives such as the European High Performance Computing Joint Undertaking (\href{https://www.eurohpc-ju.europa.eu/index_en}{\texttt{EuroHPC JU}}) move in this direction, but, to the best of our knowledge, they do not yet offer researchers a coordinated alternative to commercial AI products at comparable scale and convenience. 

The third concern is environmental. Training and querying frontier models consume energy and water at a scale that is still poorly documented~\cite{luccioni2024power,li2025making}, and a research culture that multiplies AI queries adds to that footprint. Our proposal does not reduce the cost of any single query, but it promotes a sparing use of AI. Coordination around a shared list reduces redundant runs of the same problem through the same models, and the emphasis on verification and digestion directs effort to AI output that already exists rather than to generating more of it. This reduction is a small contribution to a problem that, like the other two, calls for decisions at the level of institutions and policy. 

One such decision would follow the precedent of high-performance computing and create an analogous public resource for AI. Although its implementation lies outside the scope of this proposal, we identify a few key benefits of a coordinated, publicly governed AI resource. To start, pooled funding would cost less than several uncoordinated individual subscriptions. Also, open access across a local or global research community would reduce disparities between groups with different financial means. Beyond these economic benefits, centrally governed systems could better protect personal information and sensitive research data. Under the same governance, a unified strategy could train researchers to use AI resources efficiently and ethically. Yet such a resource would face challenges of its own, including substantial upfront costs, the difficulty of keeping pace with rapidly improving commercial models, and the need for transparent governance. Should it be created, public and commercial options will therefore likely coexist, and the research community would benefit from having both at its disposal. Large experimental facilities offer a funding precedent. For example, CERN is financed by its member states and has recently accepted private donations toward a flagship project for the first time~\cite{banks2026cern}. Should such a resource exist, curated and attributed records of problems, attempts, and verifications, such as those of \opencontext, could serve as training and evaluation data for it, and as a record of how AI is used in research practice.

While our proposal advocates for a responsible use of AI, not every researcher shares this starting point. Some hold that AI models should be used only marginally and with great caution, or not at all. We think this position deserves a hearing. Part of the concern underlying it is that current models produce fluent text that can be wrong,  including errors that are costly to detect~\cite{kulkarni2024future}. Even as AI models advance, concerns remain about AI's impact on learning and on the next generation of researchers. Growing evidence suggests that extensive reliance on AI assistants accumulates a cognitive debt, in which the skills that a model takes over---close reading, writing, step-by-step reasoning---weaken with disuse~\cite{kosmyna2025cognitivedebt}. A related open question is how researchers will acquire the judgment that type-\ref{cat:program} tasks demand once type-\ref{cat:closed} tasks are delegated. So far, this judgment has grown out of years of type-\ref{cat:closed} work, and checking a result trains differently from struggling toward one. It is conceivable that the training of future generations of researchers may therefore need to preserve, or even lengthen, a period of unassisted work on type-\ref{cat:closed} tasks. Our proposal neither settles nor tackles this debate. In the infrastructure we propose, researchers may contribute problems, verify claims, and digest material without any AI  assistance but it does require that AI-generated material be labeled as such and pass through human scrutiny before it counts as progress. The case study will thus be able to record how much of its progress comes from each mode of work.

\subsection{Shortcomings}\label{sec:shortcomings}

Our proposal has some limitations; in what follows, we list the ones we consider most serious, together with the partial remedies we can offer. We leave it to the case study report to assess whether the proposal is beneficial, in that it achieves the goals it pursues, or whether it is instead detrimental.

First, the credit that the database records is not (yet) legible to institutions that make career decisions. Tenure committees, prize and fellowship committees, and prospective advisors are used to weighing papers. For years to come, they may not know what to make of a record that distinguishes posing, digesting, verifying, and solving open problems, nor how to weigh these contributions against one another. A researcher who invests heavily in the platform, especially an early-career one, could therefore see that investment go unrecognized. Two measures limit this risk. First, contributions to the database complement traditional publications rather than replacing them; second, the progress reports on the case study, starting with the white paper of Sec.~\ref{subsec:timeline}, will list their contributors as authors, so that participation leaves a trace in a form that committees already recognize. 

Second, the community-driven selection process we envision is exposed to popularity bias. The community's judgment of which problems matter the most may end up reflecting the taste of a few individuals who argue the longest, supervise the most students, or enjoy the most visibility. Minority and speculative directions, which quantum foundations has long valued, are the ones most at risk of being crowded out. The criteria of \firstbox~reduce the bias, since they ask that a problem be traceable to a stated goal {{rather than}} endorsed by a majority, but they do not remove it. We therefore present our list of open problems as a starting point open to revision, and we encourage researchers who prefer to pursue problems outside it. 

Third, a live record of partial results can produce noise. Fast-moving fields and the pressure to post first can fill the database with hasty or redundant submissions. The record can also be gamed: a researcher can make lightweight contributions to several problems to secure authorship on as many papers as possible, without deserving more acclaim than a researcher who contributes a great deal to one problem. Moderation and contribution guidelines limit the damage, but both demand labor that a small community may struggle to supply, as noted in Sec.~\ref{subsec:timeline}. We thus confide in researchers' self-monitoring and responsibility, and leave to the one-year report the assessment of such noise.

Fourth, finer-grained credit creates more opportunities for dispute. A record of who contributed what and when settles some disagreements, but raises others. For example, about the weight of a partial result or about the order of two contributions. The procedures of Sec.~\ref{subsec:coordination} are designed for a small community, and may not scale should the number of contributors rise excessively.

Fifth, independent verifiers do not guarantee independent checks. For each solution without a peer-reviewed publication supporting it,  Sec.~\ref{subsec:coordination} requires verification by a minimum of three independent skilled human researchers. However, these researchers may still rely on the same AI-generated argument or code, or delegate their check to the same few AI agents, as the solution's contributor, in which case their endorsements share whatever error that common source contains. A brief account of whether the verifier checked the key steps leading to the solution directly or reached it by following a different argument would partially overcome this issue and make the endorsements more informative. An entry would then show how many researchers endorse a solution \emph{and} what each endorsement rests on. Such accounts enhance the visibility of shared errors, but at the price of additional verification labor.

Sixth, our indicators of acceleration measure elapsed time. However, the time needed to generate a claimed solution and to establish its correctness are distinct quantities, and AI assistance may shorten only the first. Elapsed-time indicators could then overstate the acceleration. To address this limitation, approximate records of the effort spent on checking, explaining, correcting, and moderating each claim could complement the timestamps of Sec.~\ref{subsec:timeline}, which separate the time to generate the solution from the time to establish its correctness through the dates on which a problem becomes ``\texttt{under revision}'' and ``\texttt{solved}''. Together, the timestamps and effort records would show whether faster generation comes with a growing backlog of unverified claims, i.e., whether the database accumulates claims faster than the community can digest them. Nonetheless, the caveat of Sec.~\ref{subsec:timeline} still applies: with no controlled comparison available, such records describe the case study without establishing what caused the observed pace. The same caveat governs the reading of a successful case study. Better curation, greater attention to the listed problems, or the particular researchers who take part could each produce an improvement, which implies that success would not by itself show how much of the benefit came from AI use. The AI-use records and timestamps merely inform, but do not definitively answer, this question.

Seventh, our methodology is exposed to the ``bitter lesson''~\cite{sutton2019bitter}: approaches that encode human knowledge pay off at first, but general methods that scale with computation eventually overtake them. The decomposition of an agenda into near-term problems, the feasibility judgments of \firstbox, and the division of labor between humans and AI are human knowledge of this kind. The reported finite-time blowup for the Navier--Stokes equations, found by roughly ten thousand agents working largely autonomously~\cite{openai2026finitetimeblowup,openai2026navierstokesrepo}, suggests that such structure may soon matter less for solving problems. The lesson, however, concerns how capable systems are built, not which problems deserve attention or how a community absorbs their solutions. If solving scales with computation, then questions that matter, verification, and understanding become the scarce resources, and a curated list with unambiguous success criteria is what a large-scale search needs.

The last limitation is that unequal access to AI could determine how labor is divided among contributors. Crediting digestion and verification allows researchers without access to frontier models to contribute, but the same credit could confine them to checking results that better-equipped researchers generate. This is an undesired outcome, since researchers with limited access should retain meaningful opportunities to pose problems, influence the agenda, and contribute to solutions. The record of who contributed what will show whether such a division emerges, and the one-year assessment of Sec.~\ref{subsec:timeline} will examine it.

\subsection{Future directions}
A natural longer-term extension of this proposal would be to move beyond a repository of open problems toward an interactive, structured map of the research field itself. Such a resource could incorporate not only open questions and conjectures, but also suitably formalized definitions, examples, counterexamples, lemmas, theorems, experimental results, and other established pieces of knowledge, together with explicit relationships between them and links to their provenance in the literature. Existing results could be incorporated retrospectively and contributed as research progresses.

The resulting structure would provide both human researchers and AI agents with a navigable representation of what is known, how different results depend upon and relate to one another, and where uncertainties or gaps remain. The open problems at the core of our current proposal would occupy the unexplored boundary of such a map: places where established knowledge ends and concrete opportunities for further research begin. 

Such a resource would also serve the community by facilitating and accelerating the peer-review process. Interest is already growing in the idea that formalizing concepts and proofs within proof assistants~\cite{moura2021lean4} could reduce the burden on referees. A journal could ask that a manuscript present the human-readable path to a proof and its essential steps, while an accompanying file contain the formal version, checked mechanically or, better still, certified by an independent verification service. Referees could then concentrate on the relevance of a result and on whether a more elegant or illuminating proof path exists, since a correct proof need not be an elegant one. Especially for a small subfield such as generalized contextuality, a formalized repository would prove useful for such a task, providing a centralized place where concepts and definitions are organized, discussed, agreed upon by the community, and connected to literature.

Formalization, however, has a limit that such a repository should make explicit. A machine-checked proof establishes a conclusion within the definitions and assumptions that the formal statement encodes. Whether the formal statement captures the intended scientific question is a separate matter, which no proof assistant settles and which human researchers must still establish. Formalization thus relieves a referee of checking each step of a proof, but not of checking that the statement proved is the intended one. Our case study provides an example. The derivation of a noncontextuality inequality starts from operational equivalences among procedures (Sec.~\ref{subsec:background-contextuality}). A theorem can take these equivalences as hypotheses, and a formal proof then certifies the inequality given the hypotheses. In an experiment, the equivalences must instead be inferred from finite data, with the statistical uncertainty that the inference carries; Problem~IV of Sec.~\ref{subsec:program-to-problems} asks what this inference costs. A formally verified theorem that assumes the equivalences therefore does not, by itself, support a conclusion about an experiment that only estimates them. The repository should preserve the distinction alongside each result, by recording which definitions and assumptions the formal statement encodes, whether each assumption is taken as a hypothesis or inferred from data, and who checked, and how, that the formal statement matches the question it is meant to answer. The same gap explains why the rules of Sec.~\ref{subsec:coordination} treat machine-checked formalization as strengthening human verification without replacing it.

A structured map could also serve as a research apprenticeship environment, providing students with progressively harder, genuinely useful tasks ranging from verifying and formalizing established results  to identifying gaps and ultimately tackling the open problems at the boundary. 

In sum, such an infrastructure would constitute a useful resource for researchers, referees and students. Its development, however, would be a substantially more ambitious undertaking than the case study considered here, and we leave its design and implementation to future work informed by the experience of building and sustaining the present database.

A further extension concerns the inclusion, in the present infrastructure, of a space dedicated to challenges to the research agenda itself. Research on type-\ref{cat:program} tasks is carried out from two positions, often by different parties and sometimes by the same person: a \emph{constructive} one, which builds the theory, and a \emph{critical} one, which questions it. Both are valuable: criticism keeps a community from turning into a self-confirming bubble, and it improves the theory it targets by clarifying concepts and exposing weak foundations before effort is invested in them\footnote{Within generalized contextuality, exchanges of this kind already exist~\cite{schmid2024addressing,catani2022reply,hance2024commentwhyinterferencephenomena}, which improved the current understanding of our concepts and their limitations and  identified significant loopholes in tests of generalized contextuality, such as the requirement of tomographic completeness~\cite{schmid2025shadowssubsystemsof,gitton2024system,gitton2022solvablecriterion,pusey2019contextuality,muller2023testing}.}. The present design of our database accommodates challenges to a claimed solution and to the statement of a problem. Community members can also suggest goals and reassess them periodically (Sec.~\ref{subsec:perspective}). The design offers, however, no place for a sustained challenge to the goals of Sec.~\ref{subsec:contextuality-program}. 
    
A community-driven agenda that admits no such challenge risks becoming a consensus machine, in which the agenda reflects the taste of the most vocal or the best-connected researchers (see Sec.~\ref{sec:shortcomings}). If the case study succeeds with its fixed list of problems, a second round will therefore add challenges as an entry type of their own. A challenge is attached to a goal, not to a problem; it states the objection, the assumption or motivation it contests, and what the goal would lose if the objection held. Unlike a problem, a challenge has no solution. It is an open arena for discussion, kept active until the community revises the goal or the objection is withdrawn, and it may spawn concrete problems, curated under \firstbox~like any other, whose answers inform the dispute. An example of this kind is a problem that asks whether a no-go result follows from a stated set of assumptions: its answer is unambiguous, whereas the reasonability of the assumptions remains open to debate, much as Bell's theorem is not disputed while researchers still argue about which of its assumptions to abandon. Contributions to a challenge would be credited like any other. Designing the format, status, and curation of such entries requires experience that the first round is meant to provide, and we leave it to the reassessment of Sec.~\ref{subsec:timeline}. In the meantime, researchers who hold such challenges are invited to post them as blog entries in \opencontext, which the moderators will collect and use as the starting material for that second round.

\subsection{Concluding remarks}

We close by stressing the scope of what we propose. We do not present this methodology as the only, or even the best, way forward, and we mean this statement literally. It is one concrete, testable proposal among many possible answers to how AI tools can be used innovatively, a question that every technical research community now faces. We do not intend it to become a standard or dominant practice, nor to bind researchers to a fixed agenda or freeze a community around a single settled goal. The proposal serves two purposes: accelerating research within the subfield chosen as a case study, and stimulating discussion, inviting criticism, and prompting comparable efforts in other subfields. If the proposal achieves only the second purpose, it will still have been worthwhile. If it also helps a community coordinate more effectively and more fairly around a shared agenda, it will have achieved considerably more.

We expect some of the organizational practices and infrastructure we suggest to evolve once implemented, provided failures are examined carefully and successes are built upon. Our methodology could be subject to a network effect~\cite{katz1985network,shapiro1999information}---the phenomenon by which a platform's usefulness grows with its number of users.  If the case study succeeds, we therefore expect the methodology to also be effective at increasingly larger scales. This expectation remains to be tested. The contextuality community is small and well defined, and a favorable outcome may owe much to its shared vocabulary, existing relationships, and voluntary expert effort. The one-year assessment of Sec.~\ref{subsec:timeline} should therefore identify how much the outcome depended on these features, and thereby which of them could transfer to larger communities and which would call for a different form of organization.

Our central point, however, does not depend on those details. Growing evidence shows that LLMs can produce knowledge-based material of high scientific value, and that they can do so at a surprisingly fast rate. Creatively rethinking how to organize effort (of both humans and AI agents) and how to tackle the task of curating a rapidly growing body of literature collectively will be crucial for striking a balance in which research is not merely accelerated and accumulated, but  also incorporated. Otherwise, we risk starving on isolated islands in an ever-growing sea of AI-generated scientific material, surrounded by results that nourish no one because they connect to nothing.

\section*{Author contributions}

RW, EG, RBPP, and JHS conceptualized the project and revised the entire manuscript. RW conceived \opencontext, formulated the initial ideas, wrote the first draft, and organized the collaboration. JHS, DS, LC, RW, and YY shaped the research agenda, its organization around three goals, and its connection to the existing literature. TH, UC, YZ, and YY refined Sec.~\ref{sec:case-study}. LW, WFB, KB, CB, RDB, and EZC contributed to several discussions around the presentation of the manuscript. KB contributed the perspective of Sec.~\ref{sec:discussion-outlook} and reworked its presentation. NYH, MBP, SFH, BA, LC, TH, GW, MD, FS, DS, CB, ABS, and DRMA-S commented extensively on the manuscript, improved its presentation, and helped revise its central ideas. NYH, SFH, and MBP supervised the project. CRiC contributed by commenting parts of the draft, posing problems, and suggesting a new title. WFB contributed to posing problems and writing the last section.

JB developed the \opencontext~website and implemented its public database and its submission and moderation workflows, with the assistance of Claude Code. RW, JB, and JHS moderated the platform and helped refine the website.

The problems in \opencontext~were posed as follows: Problem~1 by RW, Zacharie Van Herstraeten, DS, TH, UC, and Nicolas J. Cerf; Problem~2 by Zacharie Van Herstraeten, RW, TH, UC, and Nicolas J. Cerf; Problems~3 and~42 by RW and JHS; Problems~4 and~9 by YZ; Problem~5 by DS, JHS, and Robert W. Spekkens; Problem~6 by VPR and RW; Problems~7, 10, 13, and 16--18 by CRiC; Problems~8, 11, 14, 15, 20, and 28 by RW; Problem~12 by Victoria J. Wright and M\'at\'e Farkas (who are not co-authors, as explained below); Problem~19 by RW and Ernesto F. Galv\~{a}o; Problem~21 by RW and DRMA-S; Problem~22 by RDB; Problem~23 by WFB and NYH; Problems~24 and 30--32 by RW and EZC; Problem~25 by DS; Problems~26 and~27 by DS, ABS, and JHS; Problem~29 by VPR, JHS, and ABS; Problem~33 by JHS; Problem~34 by LW; Problems~35--39 by EZC; Problem~40 by PRD; Problem~41 by RW and Jack Davis; Problem~43 by FS and MD; Problem~44 by RBPP; Problem~45 by RDB, LC, and Ricardo Faleiro; and Problem~46 by BA. Problems~5 and~12 are the only ones not original to \opencontext; they were first formulated in Refs.~\cite{schmid2021unscramblingomelettecausationinference} and~\cite{wright2023invertible}, respectively. Progress on these problems should primarily credit these references and their authors.

\section*{Statement on the use of AI}

The first draft was written by humans, and AI tools were subsequently used to polish the text. AI tools also assisted with literature searches, preparing bibliography entries, casting each problem in a standard format, building the \opencontext~platform, and organizing the collaboration and the problem list. All ideas in this work, including every problem, originated with humans; AI was used only to polish or lightly refine the problem statements. The figures were produced with AI tools together with Inkscape and Figma. The models used were Claude Fable 5.1, Claude Fable 5.2, Claude Opus 5.5, and ChatGPT 6 Astra.

\begin{acknowledgments}

We thank Erin Knutson, Robert W. Spekkens, Filipa C. R. Peres, Ernesto F. Galv\~{a}o, Ricardo Faleiro, Zacharie Van Herstraeten, Nicolas J. Cerf, Jack Davis, Ravi Kunjwal, and Armin Tavakoli for useful correspondence, and Ernesto F. Galv\~{a}o, Zacharie Van Herstraeten, Nicolas J. Cerf, Ricardo Faleiro, and Jack Davis in particular for contributing problems without being authors of this work. UC acknowledges inspiring discussions with Zacharie Van Herstraeten, Nicolas J. Cerf, and J.~Prata. We also thank Yi-Xuan Wang, Selma Memi\'{c}, and Renan de Assis S. Sebasti\~{a}o for feedback on the website. We also thank the organizers of \href{https://quidiqua4.sciencesconf.org/?lang=en}{\texttt{QuiDiQua4 2026}} for fostering a collaborative environment that led to discussions behind some of the open problems posed in our database.

GW and RW acknowledge support from the Alexander von Humboldt Foundation. GW also acknowledges the Financial Support Programmes for Early Career Researchers, Graduate and Professional Training Center, Ulm University 2026/2027. MBP and RBPP were supported by the ERC Synergy grant HyperQ (grant no.~856432). TH and MBP acknowledge support from the BMBF project PhoQuant (grant no.~13N16110) and the EU project SPINUS (grant no.~101135699). JB acknowledges support from the IQST Sparking programme. NYH thanks the Isaac Newton Institute (INI) for Mathematical Sciences, Cambridge, for support and hospitality during the programme Mathematics of Many-Body Entanglement, where work on this paper was undertaken. NYH is also grateful for a Simons Foundation Fellowship from the INI, which receives funding from EPSRC grant EP/Z000580/1; a Visiting Fellowship from King's College, Cambridge; and the National Science Foundation grant NSF 2553574. JHS was funded by the European Commission by the QuantERA project ResourceQ under the grant agreement UMO-2023/05/Y/ST2/00143. ABS and VPR acknowledge that this work is partially carried out under the IRA Programme, project no. FENG.02.01-IP.05-0006/23, financed by the FENG program 2021-2027, Priority FENG.02, Measure FENG.02.01., with the support of the FNP. LC acknowledges funding by national funds through FCT – Fundação para a Ciência e a Tecnologia, I.P., under the support UID/50014/2025 (https://doi.org/10.54499/UID/50014/2025). BA acknowledges financial support from the Instituto Serrapilheira, Chamada No. 4 2020 and the Fundação de Amparo à Pesquisa do Estado de São Paulo Grant No. 2025/06073-7. PRD acknowledges support from CNPq/MCTI/FNDCT 22/2024 (No. 446775/2024-0). YY, DS, and RDB were supported by Perimeter Institute for Theoretical Physics. Research at Perimeter Institute is supported in part by the Government of Canada through the Department of Innovation, Science and Economic Development and by the Province of Ontario through the Ministry of Colleges and Universities. YY was also supported by the Natural Sciences and Engineering Research Council of Canada (Grant No. RGPIN-2024-04419). CRiC acknowledges the funding from the European Union's Horizon 2020 research and innovation programme under the Marie Sklodowska-Curie grant agreement No 101262877, Project TPSQCrypto. Views and opinions expressed are however those of the author(s) only and do not necessarily reflect those of the European Union or European Research Executive Agency. Neither the European Union nor the granting authority can be held responsible for them. MD acknowledges the support of the UK Engineering and Physical Sciences Research Council and the Quantum Advantage TurboCHarger (QATCH) Programme. This study was also supported by the Research Center of the German Institute for Interdisciplinary Social Policy Research (DIFIS-SOFO), with funding from the Funding Network for Interdisciplinary Social Policy Research (FIS) of the German Federal Ministry of Labour and Social Affairs.

The views and opinions expressed in this work are those of the authors alone and do not reflect those of their affiliated institutions or funding agencies. Mention of commercial AI products is for illustration only and does not constitute an endorsement; the authors have no affiliation with the companies that develop them.

\end{acknowledgments}

\bibliography{bib}

\end{document}

%% file: preamble.tex
\usepackage[utf8]{inputenc}
\usepackage[english]{babel}
\usepackage[T1]{fontenc}
\usepackage{amsmath, amsthm, amssymb, amsfonts}
\usepackage{mathtools}
\usepackage{physics}
\usepackage{bm}
\usepackage{bbm}
\usepackage{dsfont}
\usepackage{braket}
\usepackage{xfrac}
\usepackage{cancel}
\usepackage{dcolumn}
\usepackage[dvipsnames]{xcolor}
\usepackage[normalem]{ulem}

\usepackage[colorlinks=true, linktocpage=true]{hyperref}
\hypersetup{allcolors = color_scheme!90!black}
\usepackage{cleveref}

\usepackage{graphicx}
\usepackage[table,xcdraw]{xcolor}
\definecolor{color_scheme}{RGB}{206, 8, 8}
\definecolor{color_problem_box}{RGB}{238, 180, 38}
\hypersetup{
    allcolors  = {color_scheme!90!black},
}

\usepackage{enumitem}
\newlength{\itemlabelwidth}
\newlength{\itemtwolabelwidth}
\usepackage{tikz}
\usetikzlibrary{arrows.meta, decorations.pathmorphing, shapes.geometric}

\usepackage[most]{tcolorbox}
\tcbuselibrary{theorems}

\newtcolorbox[auto counter, number within=section]{definitionbox}[1]{
    colframe=blue!75!black,
    colback=blue!5!white,
    title={Definition~\thetcbcounter: #1},
}

\newtcolorbox[auto counter, number within=section]{examplebox}[1]{
    colframe=green!50!black,
    colback=green!5!white,
    title={Example~\thetcbcounter: #1},
}

\newtcolorbox[auto counter, number within=section]{remarkbox}[1]{
    colframe=red!70!black,
    colback=red!5!white,
    title={Remark~\thetcbcounter: #1},
}

\newtcolorbox[auto counter, number within=section]{openproblembox}[2][]{%
  attach boxed title to top center = {yshift=-8pt},
  colback      = color_scheme!5!white,
  colframe     = color_scheme!40!black,
  halign       = flush left,
  fonttitle    = \bfseries\sffamily,
  colbacktitle = color_scheme!95!black,
  title        = #2,#1,
  enhanced,
  float        = h,
}

\tcbset{
  posers/.style={
    after upper={\par\smallskip\hfill{\small\itshape #1}},
  },
  posers tab/.style={
    overlay={
      \node[anchor=north east, inner sep=3pt, font=\small\sffamily,
        fill=color_scheme!95!black, text=white,
        draw=tcbcolframe, line width=0.5mm, rounded corners=1mm]
        at ([xshift=-10pt,yshift=8pt]frame.south east) {#1};
    },
    bottom=12pt,
  },
}

\newtcolorbox[auto counter, number within=section]{openproblemboxtwo}[2][]{%
  attach boxed title to top center = {yshift=-8pt},
  colback           = color_scheme!5!white,
  colframe          = color_scheme!40!black,
  halign            = flush left,
  fonttitle         = \bfseries\sffamily,
  colbacktitle      = color_scheme!95!black,
  boxed title style = {colback=color_scheme!95!black, text width=0.9\linewidth, halign=center},
  title             = #2,#1,
  enhanced,
  float             = h,
}

\newtcolorbox{criteriobox}[2][]{%
  attach boxed title to top center = {yshift=-8pt},
  colback      = color_problem_box!5!white,
  colframe     = orange!50!black,
  halign       = flush left,
  fonttitle    = \bfseries\sffamily,
  colbacktitle = color_problem_box!95!black,
  title        = #2,
  enhanced,
  float        = t,
}

\newtcolorbox{criterioboxwide}[2][]{%
  attach boxed title to top center = {yshift=-8pt},
  colback      = color_problem_box!5!white,
  colframe     = orange!50!black,
  halign       = flush left,
  fonttitle    = \bfseries\sffamily,
  colbacktitle = color_problem_box!95!black,
  title        = #2,
  enhanced,
}

\newcommand{\firstbox}{\hyperlink{box_1}{\color{color_scheme}{{Box~I}}}}

\newcommand{\secondbox}{\hyperlink{box_2}{\color{color_scheme}{{Box~II}}}}

\newcommand{\thirdbox}{\hyperlink{box_3}{\color{color_scheme}{{Box~III}}}}

\theoremstyle{plain}

\theoremstyle{definition}

\usepackage{soul}

\usepackage{fontawesome5}

\definecolor{johncolor}{RGB}{35,80,210}

\newcommand{\arxiv}{\href{https://arxiv.org/}{\texttt{arXiv}}}

\newcommand{\opencontext}{\href{https://open-contexts.com/}{\texttt{OpenContexts}}}

\newcommand{\relativetomographysamplecomplexity}{\hyperlink{op:relative-tomography-sample-complexity}{\color{color_scheme}{\textsc{Problem IV}}}}